\documentclass[
    prd,           
    twocolumn,      
    superscriptaddress, 
    preprintnumbers, 
    showpacs,      
    nofootinbib,   
    amsmath,amssymb, 
    aps            
]{revtex4-2}
\usepackage[english]{babel}

\usepackage{amsmath}
\usepackage{amsfonts, dsfont}
\usepackage{slashed}
\usepackage{graphicx}
\usepackage{float}
\usepackage{slashed}
\usepackage{tikz}
\usepackage{subcaption}
\usepackage[compat=1.1.0]{tikz-feynman}
\usepackage[colorlinks=true, allcolors=blue]{hyperref}

\newcommand{\beq}{\begin{equation}}
\newcommand{\eeq}{\end{equation}}

\newcommand{\bea}{\begin{eqnarray}}
\newcommand{\eea}{\end{eqnarray}}

\begin{document}
\preprint{JLAB-THY-26-5082}

\title{Nucleon Pseudodistributions in the Spectator Diquark Model}

\author{Fatma Aslan}
\email[e-mail: ]{fatma.aslan@aamu.edu}
\affiliation{Department of Physics, Chemistry and Mathematics, Alabama A\&M University, Normal, Alabama 35762, USA}
\affiliation{Thomas Jefferson National Accelerator Facility, Newport News, VA 23606, USA}
\affiliation{Department of Physics, University of Connecticut, Storrs, CT 06269-3046, USA}

\author{Joe Karpie}
\email[e-mail: ]{jkarpie@jlab.org}
\affiliation{Thomas Jefferson National Accelerator Facility, Newport News, VA 23606, USA}

\author{Asli Tandogan}
\email[e-mail: ]{asli.tandogan\_kunkel@uconn.edu}
\affiliation{Department of Physics, University of Connecticut,
Hartford, CT 06103, USA.}

\author{Thomas Tarutin}
\email[e-mail: ]{thomas.tarutin@stonybrook.edu}
\affiliation{Department of Physics and Astronomy, Stony Brook University, Stony Brook, NY 11794, USA}
\affiliation{Department of Physics, University of Connecticut, Storrs, CT 06269-3046, USA}

\begin{abstract}
We study parton pseudo-distribution functions in the diquark spectator model and benchmark its controlled approach to the traditional light-cone parton distribution functions. We derive analytic expressions for the pseudodistributions, then evaluate them numerically to study the convergence in this specific model to the light-cone limit for scales achievable in modern lattice QCD calculations. Our focus is how pseudodistributions approach the light-cone distribution, their behavior at realistic scales, and how these trends differ between flavors of quarks. These model-dependent power corrections provide a clear estimate of convergence systematics in simple analytic QFT settings.
\end{abstract}

\maketitle

\section{Introduction}

    Parton distribution functions (PDFs) describe a hadron's internal structure along the direction of motion. Their generalization can provide insight into how the internal constituents contribute to the mass and spin of the hadron they are in. The PDFs are also critical inputs for predictions of various experimental cross sections and asymmetries. PDFs contain longer distance dynamics than perturbative Quantum Chromodynamics (QCD) is capable of, requiring alternative approaches such as global analysis or lattice QCD are used.

    Parton distributions are related to specific experimental observables via factorization theorems~\cite{Collins:2011zzd}. Similar relations can be made between parton distributions and matrix elements calculated in lattice QCD. Lattice QCD is an ab-initio systematically improvable approach to QCD that requires significant computational resources to perform calculations of these observables. Systematic effects are typically determined of a few (3-5) values of the relevant parameter at great computational expense and extrapolated away. This makes the analysis of errors, such as the power corrections of factorization, difficult to study in QCD. 

    Alternatively, models of quark interactions can be studied as an analytically tractable surrogate for QCD. With parameters tuned to replicate important features, analytical models of the same matrix elements can be used to inform expectations of lattice QCD calculations. In this work, we use the spectator diquark model to study the partonic structure of the proton. The proton is approximated as a quark and a diquark, with some interaction vertex, and the quark's parton distributions are studied at leading order in the model coupling. The specific particle masses and the interaction strength and form are tuned to reproduce measured QCD properties.

    In this work, we focus on the longitudinal leading twist parton structure through parton distribution functions (PDFs) and pseudodistributions (pseudo-PDFs)~\cite{Radyushkin:2017cyf}. The proton has 3 leading twist PDFs, the unpolarized, helicity, and transversity PDFs which describe the fraction of the total longitudinal momentum that the partons hold, as well as asymmetries in the distributions for different spin configurations. While PDFs may not be calculable in lattice QCD, pseudo-PDFs are. However, they contain a systematic bias known as ``power corrections'' which causes deviation from the light-cone behavior. The spectator diquark model is used to study the size of this systematic bias at values realistic for lattice QCD computation. Spectator models have been used previously to study related quasi-distributions (quasi-PDFs)~\cite{Ji:2013dva} in Refs~\cite{Gamberg:2014zwa, Bhattacharya:2020xlt, Bhattacharya:2020jfj, Bhattacharya:2021boh,Bhattacharya:2018zxi, Bhattacharya:2019cme, Ma:2019agv, Luo:2020yqj, Tan:2022kgj} 

    This work is organized as follows. Sec.~\ref{sec:pdf_def} defines the parton distributions to be studied. Sec.~\ref{sec:spect} presents the PDFs and pseudo-PDFs in the spectator diquark model. Sec.~\ref{sec:numerical} provides numerical implementation of the up and down quark pseudodistributions demonstrating their convergence to the light-cone distribution. Finally, Sec.~\ref{sec:conc} summarizes and concludes the discussion.
    
\section{Parton Distributions}\label{sec:pdf_def}
In QCD, parton structure is described most frequently by the light-cone parton distribution function (PDF). This object is the Fourier transform of the light-cone Ioffe time distribution~\cite{Braun:1994jq} (ITD) which is defined below. There also exist off light-cone distributions, such as the quasi-PDF~\cite{Ji:2013dva}, the pseudo-PDF and pseudo-ITD~\cite{Radyushkin:2017cyf}, the primordial TMD/unintegrated TMD~\cite{Musch:2010ka,Radyushkin:2017cyf} and the virtuality distribution~\cite{Radyushkin:2014vla}, all of which have the advantage that, in principle, they could be inferred from lattice QCD matrix elements. See Ref.~\cite{Radyushkin:2019mye} for a review of these off light-cone distributions and the relationships between them. We summarize the relevant ones below.

The quark distributions all begin with the forward hadronic matrix element of a non-local bilinear
\begin{equation}
    M^{[\Gamma]}(P,z) = \langle P, S | \, \bar{q}(z) \, \Gamma \, W(z;0) \, q(0) \,| P, S \rangle\,,\label{eq:matelem}
\end{equation}
where $W$ is a Wilson line connecting the quark fields and $\Gamma$ is some Dirac matrix. In the light-cone case $z^2=0$, the light-cone separation $z =(0^+, z^-,\mathbf{0}_\perp)$ is defined by the direction of motion in the frame where the proton has momentum $P=(P^+, \frac{M^2}{2P^+}, \mathbf{0}_\perp)$. The specific choices of $\Gamma=\gamma^+, \gamma^+\gamma_5$, and $\gamma^+ \gamma^\perp \gamma_5$ give the leading twist quark PDFs of the nucleon, unpolarized $f_1(x)$, helicity $g_1(x)$, and transversity $h_1(x)$. Up to conventional powers of the hadron momenta, this matrix element defines the ITD~\cite{Braun:1994jq}, which we label as $I^{[\Gamma]}(\nu,\mu^2)$, where $\nu=P\cdot z$ is called the Ioffe time. 

For $z^2\neq0$,  a Lorentz decomposition of $M$ is required to define the standard pseudo-ITDs, which was first calculated with lattice QCD in the pioneering 2011 work of Musch et al.~\cite{Musch:2010ka}.  The pseudo-ITD $\mathcal{M}^{[\Gamma]}(\nu,z^2)$ is defined by the same linear combination of Lorentz invariant functions used to define the light-cone ITD~\cite{Musch:2010ka,Orginos:2017kos, Balitsky:2021qsr, Balitsky:2021cwr, HadStruc:2022yaw, Bhattacharya:2022aob, Bhattacharya:2023jsc, Bhattacharya:2025yba, Radyushkin:2023ref}. In renormalizable theories, the ITD and pseudo-ITD will contain UV and collinear divergences. The collinear divergence in the pseudo-ITD is regulated by the off-light-cone scale $z^2$ while using lattice-calculable UV renormalization schemes. 

In QCD, for a given Dirac operator $\Gamma$, the PDF $f^{[\Gamma]}(x,\mu^2)$ is defined as the inverse Fourier Transform (FT) of the ITD
\begin{eqnarray}
f^{[\Gamma]}(x,\mu^2) = \int_{-\infty}^\infty \frac{d\nu}{2\pi} e^{-i\nu x} I^{[\Gamma]}(\nu,\mu^2) \, .
\end{eqnarray}
While the PDF is boost invariant, it is defined based upon the direction of motion.
In a completely Lorentz covariant manner, the pseudo-PDF and pseudo-ITD are related by the same inverse FT
\begin{eqnarray}
\mathcal{P}^{[\Gamma]}(x,z^2) = \int_{-\infty}^\infty \frac{d\nu}{2\pi} e^{-i\nu x} \mathcal{M}^{[\Gamma]}(\nu,z^2) \,.
\end{eqnarray}
The support $x\in[-1,1]$ for the PDF and pseudo-PDF are a feature of the Lorentz invariant structure of all possible Feynman diagrams~\cite{Radyushkin:2014vla}. 

Another frame dependent object is the unintegrated TMD, also called the primordial or straight link TMD. The unintegrated TMD is defined as
\begin{equation}
   F^{[\Gamma]}(x,k^2_\perp) = \int_{-\infty}^\infty \frac{d\nu}{2\pi} e^{-i\nu x} \int d^2 z_\perp e^{-ik_\perp \cdot z_\perp}   \mathcal{M}^{[\Gamma]}(\nu,z^2)  \,.
\end{equation}
where the separation $z=(0^+,z^-,\mathbf{z}^\perp)$. Like the PDF and quasi-PDF, it is defined based upon the direction of motion. Like the PDF and pseudo-PDF, it is invariant under boosts in the direction of motion. This TMD can be integrated in $k^2_\perp$ to obtain the PDF, and its large $k_\perp^2$ behavior is what governs the collinear divergences, which may require regulation. The final relation that will be used in the subsequent computations is the pseudo-PDF as another method of regulating the potentially divergent $k_\perp^2$ integration,
\begin{equation}
\label{eq:pseudo_from_TMD}
    \mathcal{P}^{[\Gamma]}(x,z_\perp^2) = \int \frac{d^2k_\perp}{(2\pi)^2} e^{iz_\perp\cdot k_\perp}F^{[\Gamma]}(x,k_\perp^2)\,.
\end{equation}

Since pseudo-PDFs are Lorentz invariant objects, the specific momenta, separation, and $\Gamma$ structure used to calculate them can be changed while reaching the same object in the light-cone $z^2\to0$ limit. Consider the unpolarized case with $\Gamma=\gamma^\mu$. The matrix element has Lorentz decomposition 
\begin{equation}
M^\mu(P,z) = P^\mu \mathcal{M}(\nu,z^2) + z^\mu \mathcal{N}(\nu,z^2) \,,
\end{equation}
where $\mathcal{M}, \mathcal{N}$ are amplitudes that depend only on the invariants $\nu, z^2$. For nucleon momentum $P = (P^+, \tfrac{M^2}{2P^+}, \mathbf{0}_\perp)$, choosing a space-like separation of $ z = (0^+, z^-, \mathbf{z}_\perp) $ along with $\mu = +$ isolates $\mathcal{M} (\nu, z^2) = M^+ (P, z) / P^+$. This calculation is actually not possible in lattice QCD. In order to Wick rotate the matrix element from Euclidean to Minkowski space, the pseudo-PDF must be calculated with a purely spatial separation \cite{Briceno:2018lfj}, not just space-like. Instead on the lattice, the choice of $\gamma^0$ and $z = (0, 0, 0, z_3)$ will allow for the isolation of the same Lorentz invariant $\mathcal{M} (\nu, z^2) = M^0 (P, z) / E$. As mentioned previously, when multiple invariant functions contribute to the light-cone PDF, such as the helicity PDF, the same combination is taken to define the pseudo-ITD. A consequence of this Lorentz invariant choice is that a pseudo-PDF calculated by integrating the unintegrated PDF will give the same pseudo-PDF as a lattice calculation with this procedure.

The related quasi-PDF~\cite{Ji:2013dva} is defined in the specific frame $P=(E,0,0,P^z)$ and $z=(0,0,0,z)$ via a similar FT where the scale argument of the pseudo-ITD is also integrated
\begin{eqnarray}
\tilde{q}(y,P_z^2) = \int_{-\infty}^\infty \frac{d\nu}{2\pi} \, e^{-i\nu y} \mathcal{M}\Big(\nu,\frac{\nu^2}{P_z^2} \Big)\,, \label{eq:quasi_pdf_def}
\end{eqnarray}
where it should be noted that even though $\mathcal{M}$ is Lorentz invariant $\tilde{q}$ is not due to the specific alignment of $p$ and $z$. Consequentially, one could not take $\mathcal{M}$ defined in the unintegrated TMD $z$ and plug into $\mathcal{M}$ and get the quasi-PDF.
Integrating over both arguments of $\mathcal{M}$ leads to quasi-PDFs having an intricate dependence on $y$ and $P^z$ generated by mixing the light-cone ($x$) and transverse ($k_\perp$) features of the unintegrated TMD. It violates the bounds on the momentum fraction that the PDF and pseudo-PDF have from Lorentz invariance~\cite{Radyushkin:2017cyf}. The natural number Mellin moments of the PDF and pseudo-PDF are finite while this integration causes almost all of the quasi-PDF's integer Mellin moments to be infinite~\cite{Radyushkin:2017lvu}. 

As can be seen, parton structure can be described in terms of different kinematical frames or integrations of the defining matrix element in Eq.~\eqref{eq:matelem}. In this work, it is through the relationship to the unintegrated TMD that the PDF and pseudo-PDF are calculated, differing by whether $z_\perp^2=0$ or not. It's important to note that the integral relationships between the pseudo-PDF and PDF do not require the OPE or appeal to the PDF's moments. Instead,  non-perturbative relations can be found by simply inverting the specific Fourier transforms to find an integral relation between pseudo-PDFs and PDFs. The review Ref.~\cite{Radyushkin:2019mye} highlights several different realizations of that relationship in terms of expansions other than the OPE/twist expansion. In this work, we instead focus on perturbative calculations of the PDF and pseudo-PDF in a Spectator Diquark model and identify their difference at a given order of perturbation theory.

\section{Spectator Diquark Model}\label{sec:spect}

\begin{figure}
    \centering
\begin{tikzpicture}
  \begin{feynman}
    \vertex (pin)  at (-3.6,-1.0) {$P$};
    \vertex (vl)   at (-2.0, 0.0);
    \vertex (vr)   at ( 2.0, 0.0);
    \vertex (kl)   at (-2.0, 2.0);
    \vertex (kr)   at ( 2.0, 2.0);
    \vertex (pout) at ( 3.6,-1.0) {$P$};

    \draw[plain, line width=1.8pt] (pin) -- (vl);
    \draw[plain, line width=1.8pt] (vr) -- (pout);

    \draw[plain] (vl) -- node[left=2pt]  {$k$} (kl);
    \draw[plain] (kr) -- node[right=2pt] {$k$} (vr);

    \draw[scalar] (vl) -- node[pos=0.5, below=2pt] {$P-k$} (vr);
  \end{feynman}

  \fill (vl) circle (1.8pt);  \fill (vr) circle (1.8pt);
\end{tikzpicture}
    \caption{The leading order diagram contributing to the matrix element in Eq.\eqref{eq:matelem} in the spectator diquark model. A parent hadron with momentum $P$ splits into an active quark with momentum  $k$ and spectator diquark with momentum $P-k$, and then recombines into the original hadronic state.}
    \label{fig:feynman}
\end{figure}
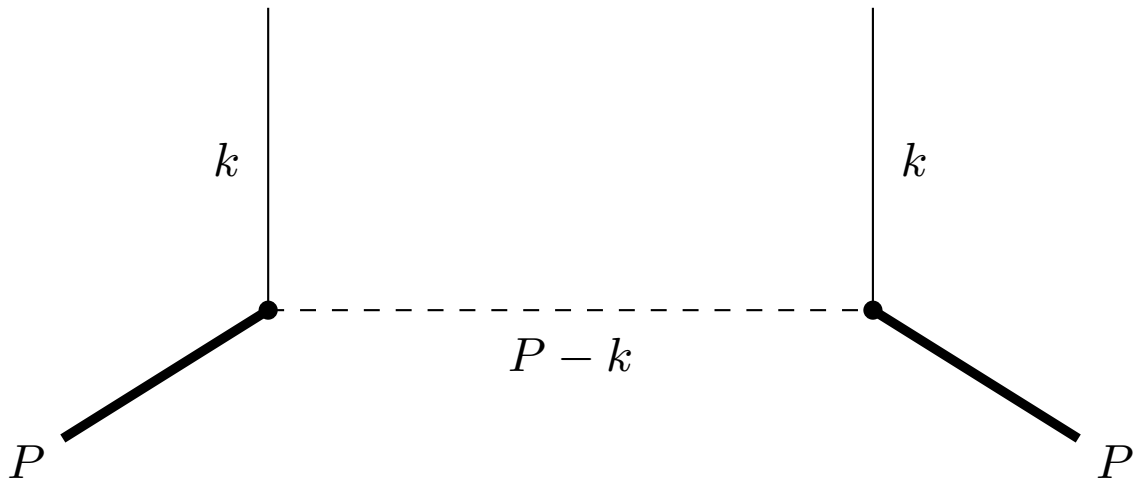

The spectator diquark model of the proton approximates the structure as containing an active quark parton which interacts with the experimental probe and the spectator comprising of the remaining diquark. There exist many variants of this model differing in their treatment of this diquark. It can be seen as a point-like particle with a Lagrangian that has a local interaction between nucleon, quark, and diquark. Another choice would be to give the interaction a non-trivial form factor. Furthermore, the internal quark spins in the diquark can be combined into a scalar or axial vector configuration. In this work, we are not interested in the PDFs of the spectators within this model, so only quark matrix elements will be calculated following the diagram in Fig.~\ref{fig:feynman}. 

In this work, a specific form factor model from Ref.~\cite{Bacchetta:2008af} will be used. Originally applied for PDFs and TMDs, Ref.~\cite{Gamberg:2014zwa} uses this same model, with a particular choice for the axial-vector polarization tensor, to calculate the leading twist quasi-PDFs. The same form factor model was used to study the leading-twist T-odd quasi-TMDs by Ref.~\cite{Tan:2022kgj}, although with a different polarization tensor from that of present work. A spectator model with local interactions was used to study the quasi-GPDs $H$ and $E$ with a scalar diquark in Ref.~\cite{Bhattacharya:2018zxi}, and all eight twist-2 GPDs with scalar and axial-vector diquarks in Ref.~\cite{Bhattacharya:2019cme}, though with a covariant polarization tensor. Ref.~\cite{Ma:2019agv} uses a spectator-antiquark model with an exponential form factor to study the quasi-PDFs and quasi-GPDs of the pion.

 The present model describes the up quark distributions as a linear combination of the contributions from a scalar and axial-vector diquark while the down quark distributions only come from an axial-vector diquark term. The model parameters are taken from fits to the parametrized unpolarized PDF from ZEUS2003~\cite{ZEUS:2002xjx} and helicity PDF GRSV2000~\cite{Gluck:2000dy}. This procedure leaves the transversity PDF as well as all the quasi-PDFs and pseudo-PDFs as predictions of the model. Future studies can test impact of different choices for the spectator model's details as well as using modern PDF parameterizations of all 3 leading twist PDFs for selecting the model parameters.

\subsection{Feynman Rules}

The model is defined by the nucleon-quark-diquark interaction and the propagators of the diquark. The active quark propagator,
\begin{align}
    G_q (k) = \frac{i (\slashed{k} + m)}{k^2 - m^2 + i \epsilon},
\end{align}
is the same in both channels. The diquark propagator for the scalar case is
 \begin{equation}
    G_s(p) =  \frac{i}{p^2- M_s^2 + i \epsilon},
 \end{equation}
and axial-vector case is
\begin{equation}
    G_a(p) =  \frac{i \, d^{\mu\nu}}{p^2- M_a^2 + i \epsilon},
\end{equation}
with polarization sum
\begin{equation}
\label{eq:LC_polarization}
    d^{\mu\nu} = -g^{\mu\nu} + \frac{n^\mu p^\nu + n^\nu p^\mu}{n\cdot p} - \frac{n^\mu n^\nu p^2}{(n\cdot p)^2},
\end{equation}
where $n$ is a reference vector satisfying $n \cdot v = v^+$ and $n^2 = 0$. Here the quark mass $m$, diquark masses $M_{s,a}$, and couplings $g_{s,a}$ are free parameters of the model.

The interactions are given by the Feynman rules for the scalar vertex
\begin{equation}
    \mathcal{I}_s(k) = ig_s \frac{k^2-m^2}{(k^2-\Lambda_s^2)^2}
\end{equation}
and the axial-vector vertex
\begin{equation}
    \mathcal{I}_a^\mu (k) = i\frac{g_a}{\sqrt2} \gamma^\mu \gamma_5  \frac{k^2-m^2}{(k^2-\Lambda_a^2)^2}\,,
\end{equation}
where each vertex comes with a dipole form-factor
\begin{align}
\label{eq:dipole_FF}
    I_j (k^2) = \frac{k^2 - m^2}{(k^2 - \Lambda_j^2)^2}, \quad j = s, a.
\end{align}
The dipole masses $\Lambda_{s,a}$ are also treated as model parameters. This choice of vertex form-factor follows the conventions of Refs.~\cite{Bacchetta:2008af, Gamberg:2014zwa}, and makes the resulting integrals UV-finite. 

We use light-cone components $v^\pm = (v^0 \pm v^3) / \sqrt 2$, and work in the frame 
\begin{align}
    P = \Big( P^+, \frac{M^2}{2P^+}, \mathbf{0}_\perp \Big), \qquad k = (k^+, k^-, \mathbf{k}_\perp),
\end{align}
where $M$ is the nucleon mass and the light-cone quark momentum fraction is $x = k^+ / P^+ \in [0,1]$. The nucleon spin density matrix is $ u \bar u = \tfrac12 (\slashed{P} + M) (1 + \gamma_5 \slashed{S})$, with 
\begin{align}
    S_L = \Big( \frac{P^+}{M}, - \frac{M}{2P^+},  \mathbf{0}_\perp \Big), \qquad S_T = (0, 0, \mathbf{S}_\perp),
\end{align}
for longitudinal and transverse polarization respectively. 

\subsection{Parton Distributions}

The diagram in Fig.~\ref{fig:feynman} with operator insertion $\Gamma$ on the active quark line gives the leading order contribution to unintegrated TMDs; 
\begin{align}
\label{eq:scalar_TMD}
    F_s^{[\Gamma]}(x,k_\perp^2) &= \frac {1}{2} \int \frac{dk^+ dk^-}{(2\pi)^2} \delta(k^+ - xP^+) \frac{i (i g_s I_s)^2}{(P-k)^2-M_s^2} 
    \notag
    \\
    & \times  \bar{u}(P,S)  \frac{i(\slashed{k}+m)}{k^2-m^2}\Gamma \frac{i(\slashed{k}+m)}{k^2-m^2} u(P,S) 
\end{align}
for the scalar diquark 
\begin{align}
\label{eq:axial_TMD}
     F_a^{[\Gamma]}(x,k_\perp^2) &= \frac {1}{2} \int \frac{dk^+ dk^-}{(2\pi)^2} \delta(k^+ - xP^+) \frac{i d_{\mu\nu} \big(i \frac{g_a}{\sqrt{2}} I_a \big)^2}{(P-k)^2-M_a^2} 
    \notag
    \\
    & \times \bar{u}(P,S)  \gamma^\mu \gamma_5 \frac{i(\slashed{k}+m)}{k^2-m^2} \Gamma  \frac{i(\slashed{k}+m)}{k^2-m^2} \gamma^\nu \gamma_5 u(P,S) 
\end{align}
for the axial-vector diquark. 

The lightcone TMDs, PDFs, and pseudo-PDFs in Eq.~\eqref{eq:pseudo_from_TMD}, are defined with an on-shell cut along the spectator line in Fig. \ref{fig:feynman}. Inserting Eq.~\eqref{eq:dipole_FF} and making the on-shell replacement $((P-k)^2 - M_i^2)^{-1} \to - 2\pi i \delta ((P-k)^2 - M_i^2)$, the unintegrated TMDs take the general form 
\begin{align}
    F_j^{[\Gamma]} (x, k_\perp^2) &= \frac{g_j^2}{2} \int \frac{dk^+ dk^-}{2\pi} \frac{N_{F_j^{[\Gamma]}}}{(k^2 - \Lambda_j^2)^4}
    \notag
    \\ & \qquad \times \delta(k^+ - xP^+) \delta ((P-k)^2 - M_j^2),
\end{align}
where $j= s, a$ for the scalar and axial channels, and $N_{F_j^{[\Gamma]}}$ is the channel-specific numerator given by the $\Gamma$, vertex, and polarization structure.

To simplify notation in the following, the TMDs for a specific leading twist PDF will be named the same and just given a $k^2_\perp$ argument. Similarly, the pseudo-PDFs will also be given the same name but with a $z^2$ argument. 

This particular implementation of spectator diquark quark is UV finite. In this situation, the pseudo-PDF will approach the PDF in the limit $z^2 \to  0$ trivially. In cases with renormalization, such as QCD, the short distance behavior will require matching between the lightcone and pseudodistributions. For modern lattice QCD calculations the dominant signal is the long distance behavior, capable of being described in this model, while the short distance behavior is a subdominant feature. Future studies can tune model parameters for spectator models with interactions exhibiting less trivial long and short distance behavior which may more accurately represent QCD at these different distance scales.

\subsubsection{Unpolarized Distributions}

First, we look at the Dirac structure $\Gamma = \gamma^+$,
\begin{align}
    f^s_1 (x, k_\perp^2) &= \frac{g_s^2}{2} \int \frac{dk^+ dk^-}{2\pi} \frac{\bar u (\slashed{k} + m) \gamma^+ (\slashed k + m ) u }{(k^2 - \Lambda_s^2)^4} 
    \notag
    \\ & \qquad \times \delta(k^+ - xP^+) \delta ((P-k)^2 - M_s^2) .
\end{align}
The unpolarized parton distributions are given by averaging over the nucleon spin so the spin dependent term vanishes; $u \bar u \to \tfrac{1}{2}(\slashed{P}+M)$. Using $\bar u u = \text{Tr} [u \bar u]$, spin averaging gives
\begin{align}
    \frac{1}{2} \sum_S \bar u (P,S) &(\slashed{k} + m) \gamma^+ (\slashed k + m ) u (P, S) 
    \notag
    \\ 
    &= \text{Tr} \Big[(\slashed{k}+m)\gamma^+(\slashed{k}+m)\dfrac{1}{2}(\slashed{P}+M)\Big] 
    \notag 
    \\
    &= 2P^+\big[ k_\perp^2 + \big( m + x M \big)^2 \, \big],
\end{align}
where we have fixed $k^+ = x P^+$. The remaining integral is performed using the on shell delta function
\begin{align}
    f^s_1 (x, k_\perp^2) &= \dfrac{g_s^2}{4\pi}\int dk^- \ \dfrac{[k_\perp^2+(m+xM)^2]}{(2xP^+k^--k_\perp^2-\Lambda_s^2)^4} 
    \notag
    \\ 
    &\qquad \times  \dfrac{1}{(1-x)} \, \delta \Big(k^- -\dfrac{M^2}{2P^+}+\dfrac{(k_\perp^2 + M_s^2)}{2P^+(1-x)}\Big) 
    \notag
    \\ 
    &=\dfrac{g_s^2}{4 \pi} \, \dfrac{(1-x)^3[k_\perp^2+(m+xM)^2]}{(k_\perp^2+\Delta_s)^4},
    \label{eq:f1_scalar_tmd}
\end{align}
where
\begin{equation}
\Delta_s =-x(1-x)M^2+(1-x)\Lambda_s^2+x M_s^2\,.
\end{equation} 
Notice here, that the large $k_\perp^2$ limit gives finite short distance behavior as expected with the dipole form-factor, and thus no UV divergences appear in the subsequent PDF or pseudo-PDF. 

The unpolarized PDF is then obtained by integrating out the transverse momentum. For an azimuthally symmetric integrand, $d^2 k_\perp = 2\pi k_\perp dk_\perp$, and so 
\begin{align}
    f^s_1 (x) &= \frac{g_s^2}{2} \int \frac{dk_\perp}{(2\pi)^2} \dfrac{k_\perp (1-x)^3 [k_\perp^2+(m+xM)^2]}{(k_\perp^2+\Delta_s)^4} 
    \notag
    \\ 
    & = \frac{g_s^2}{96 \pi^2} \frac{(1-x)^3}{\Delta_s^3} \left( \Delta_s + 2 (m+xM)^2\right).
\end{align}

The unpolarized pseudo-PDF is instead given by the transverse Fourier transform in Eq.~\eqref{eq:pseudo_from_TMD}. With the TMD in Eq.~\eqref{eq:f1_scalar_tmd}, this is
\begin{align}
    f^s_1 (x, z_\perp^2) = \dfrac{g_s^2}{4 \pi} \int \frac{d^2 k_\perp}{(2\pi)^2} e^{i z_\perp \cdot k_\perp} \, \dfrac{(1-x)^3[k_\perp^2+(m+xM)^2]}{(k_\perp^2+\Delta_s)^4}.
\end{align}
To take the integral, we make use of the standard identity
\begin{align}
    \int \frac{d^d k}{(2\pi)^d} \frac{e^{ik\cdot z}}{(k^2+m^2)^\delta} = \dfrac{2(\tfrac{\sqrt{-z^2}}{2m})^{\delta-\tfrac{d}{2}} }{(4\pi)^{\tfrac{d}{2}}\Gamma(\delta)}K_{\delta-\tfrac{d}{2}}(\sqrt{-z^2m^2}),
\end{align}
where $K_n$ are modified Bessel functions of the second kind. Decomposing the integrand using partial fractions and then applying the above identity, the pseudo-PDF is 
\begin{align}
\label{eq:scalar_f1_pseudo}
     f^s_1 (x,z^2_\perp) = &\frac{g_s^2 (1-x)^3}{64 \pi^2 \Delta_s^2} \Big[ \eta_s^2 K_2 (\eta_s) 
     \notag
     \\ &\qquad + \frac{(m+xM)^2 - \Delta_s}{6 \Delta_s} \eta_s^3 K_3 (\eta_s) \Big]
\end{align}
where we have defined $\eta_s = \sqrt{\Delta_s |z^2|}$, and the $z^2$ dependence $\eta_s = \eta_s (z^2)$ is implied.

The axial-vector case follows in much the same way. For the unpolarized distribution, Eq.~\eqref{eq:axial_TMD} becomes 
\begin{align}
    f^a_1 (x, k_\perp^2) = &\frac{g_a^2}{2} \int \frac{dk^+ dk^-}{2\pi}\dfrac{N_{f^a}}{(k^2-\Lambda_a^2)^4}
    \notag 
    \\
    & \times \delta\!\left[(P-k)^2 - M_a^2\right] \delta (k^+ - x P^+),
\end{align}
where 
\begin{align}
    N_{f_1^a} = \frac12 \bar u \gamma^\mu\gamma_5(\slashed k+m)\gamma^+ (\slashed k+m)\gamma^\nu\gamma_5 u d_{\mu\nu}
\end{align}
Inserting the polarization sum in Eq.~\eqref{eq:LC_polarization} and carrying out the numerator algebra, 
\begin{align}
    \dfrac{1}{2}\sum_S N_{f_1^a}
    &= \frac14 \text{Tr} \Big[\gamma^\mu\gamma_5(\slashed k+m)\gamma^+ (\slashed k+m)\gamma^\nu\gamma_5 (\slashed P+M)\Big]d_{\mu\nu} \notag
 \\ &= 2P^+\Big[\dfrac{(1+x^2)}{(1-x)^2}k_\perp^2+(m+xM)^2\Big].
\end{align}
Integration over the delta functions gives the unintegrated TMD
\begin{align}
    f^a_1 (x, k_\perp^2) = \frac{g_a^2}{4\pi} \frac{(1-x)^3\big[ \tfrac{(1+x^2)}{(1-x)^2}k_\perp^2+(m+xM)^2\big]}{(k_\perp^2+\Delta_a)^4}.
\end{align}

The unpolarized axial-vector PDF is then 
\begin{align}
    f^a_1 (x) = \frac{g_a^2}{96 \pi^2} \frac{(1-x)\big[ (1+x^2) \Delta_a + 2(1-x)^2 (m + xM)^2 \big]}{\Delta_a^3} 
\end{align}
where now,
\begin{align}
    \Delta_a = - x (1-x) M^2 + (1-x) \Lambda_a^2 + x M_a^2
\end{align}

Instead, taking the transverse Fourier transform of the TMD with the same Bessel function identity, the pseudo-PDF in this channel is 
\begin{align}
\label{eq:axial_f1_pseudo}
    f_1^a &(x,z_\perp)
    = \frac{g_a^2}{64 \pi^2} \frac{(1-x)}{\Delta_a^2} \Big[ (1+x^2) \eta_a^2 K_2 (\eta_a) 
    \notag
    \\
    &+ \frac{(1-x)^2 (m+xM)^2 - (1+x^2) \Delta_a}{6\Delta_a} \eta_a^3 K_3 (\eta_a) \Big],
\end{align}
with $\eta_a = \eta_a (z^2) = \sqrt{\Delta_a |z^2|}$.

The modified Bessel functions of the second kind at small argument behave as 
\begin{align}
    K_\nu (\eta) = \frac{1}{2} \, \Gamma(\nu) \left( \frac{2}{\eta}\right)^\nu + 
    \mathcal{O} (\eta^{- \nu + 2} ), \qquad \nu > 1.
\end{align}
In the lightcone limit $\eta \to 0$, only the leading piece survives. From this expansion, it is straightforward to 
see that the pseudodistributions, Eqs.~\eqref{eq:scalar_f1_pseudo} and \eqref{eq:axial_f1_pseudo}, converge to their respective PDFs in this limit. The fact that they converge exactly to the lightcone PDF demonstrates the trivial matching between the two, which is expected from the model's form-factor-regulated UV behavior.

\subsubsection{Helicity Distributions}

The helicity distributions are given by taking $\Gamma=\gamma^+\gamma^5$ and then carrying out the same procedure. The helicity numerators are
\begin{align}
    N_{g^s_1} &= \bar u (\slashed{k}+m) \gamma^+ \gamma_5 (\slashed{k}+m) u,
    \\ 
    N_{g^a_1} &= \frac{1}{2} \bar u \gamma^\mu \gamma_5 (\slashed{k}+m) \gamma^+ \gamma_5 (\slashed{k}+m) \gamma^\nu \gamma_5 u d_{\mu\nu}.
\end{align}
For these distributions, there is no spin averaging, and so the spin dependent term $\slashed{S}_L$ is kept, where we take the nucleon to be longitudinally polarized. Explicitly, 
\begin{align}
    N_{g^s_1} &= \frac{1}{2} \text{Tr} \big[ (\slashed{k}+m) \gamma^+ \gamma_5 (\slashed{k}+m) (\slashed{P} + M) (1 + \gamma_5 \slashed{S}_L) \big],
    \\ 
    N_{g^a_1} &= \frac{1}{4} \text{Tr} \big[ \gamma^\mu \gamma_5 (\slashed{k}+m) \gamma^+ \gamma_5 (\slashed{k}+m) \gamma^\nu \gamma_5  \notag 
    \\ 
    & \hspace{8em} \times (\slashed{P} + M) (1 + \gamma_5 \slashed{S}_L) \big] d_{\mu\nu}.
\end{align}
Carrying out the trace algebra and then integrating against the delta functions, the unintegrated helicity TMDs are 
\begin{align}
g^s_1 (x,k_\perp^2)
&=\dfrac{g_s^2}{4 \pi} \, \dfrac{(1-x)^3[-k_\perp^2+(m+xM)^2]}{(k_\perp^2+\Delta_s)^4},
\\
g^a_1 (x,k_\perp^2)
&=\dfrac{g_a^2}{4\pi}\, \dfrac{(1-x)^3\big[\frac{(1+x^2)}{(1-x)^2}k_\perp^2-(m+xM)^2\big]}{(k_\perp^2+\Delta_a)^4} \,.
\end{align}

Integrating over transverse momentum, the scalar diquark contribution to the helicity PDF is given by
\begin{equation}
    g^s_1 (x) = \frac{g_s^2}{96 \pi^2} \frac{(1-x)^3}{\Delta_s^3} \left( -\Delta_s + 2 (m+xM)^2\right),
\end{equation}
and the axial-vector diquark's is given by
\begin{equation}
    g^a_1 (x) = \frac{g_a^2}{96 \pi^2} \frac{(1-x)^3}{\Delta_a^3} \bigg( \Delta_a\frac{1+x^2}{(1-x)^2} - 2(m+xM)^2\bigg)\,.
\end{equation}

The calculation of the helicity pseudo-PDF requires Fourier transformation of the unintegrated helicity TMD. The scalar diquark contribution to the helicity pseudo-PDF is given by
\begin{align}
    g^s_1 (x, z^2) = \frac{g_s^2}{64 \pi^2} &\frac{(1-x)^3}{\Delta_s^2} \Big[ - \eta_s^2 K_2 (\eta_s) 
    \notag
    \\ 
    &+ \frac{(m+xM)^2 + \Delta_s}{6\Delta_s} \eta_s^3 K_3 (\eta_s) \Big],
\end{align}
and the axial-vector diquark's is given by
\begin{align}
    g^a_1 &(x, z^2) = \frac{g_a^2}{64 \pi^2} \frac{(1-x)}{\Delta_a^2} \Big[ (1+x^2) \eta_a^2 K_2 (\eta_a)
    \notag 
    \\ &- \frac{(1-x)^2 (m + xM)^2 + (1+x^2) \Delta_a}{6 \Delta_a} \eta_a^3 K_3 (\eta_a)
    \Big].
\end{align}
Both of these reproduce the respective helicity PDFs in the small $z^2$ limit, as in the unpolarized case. 

\begin{figure*}[ht]
    \centering
    \begin{subfigure}[t]{0.32\textwidth}
        \centering
        \includegraphics[width=\linewidth]{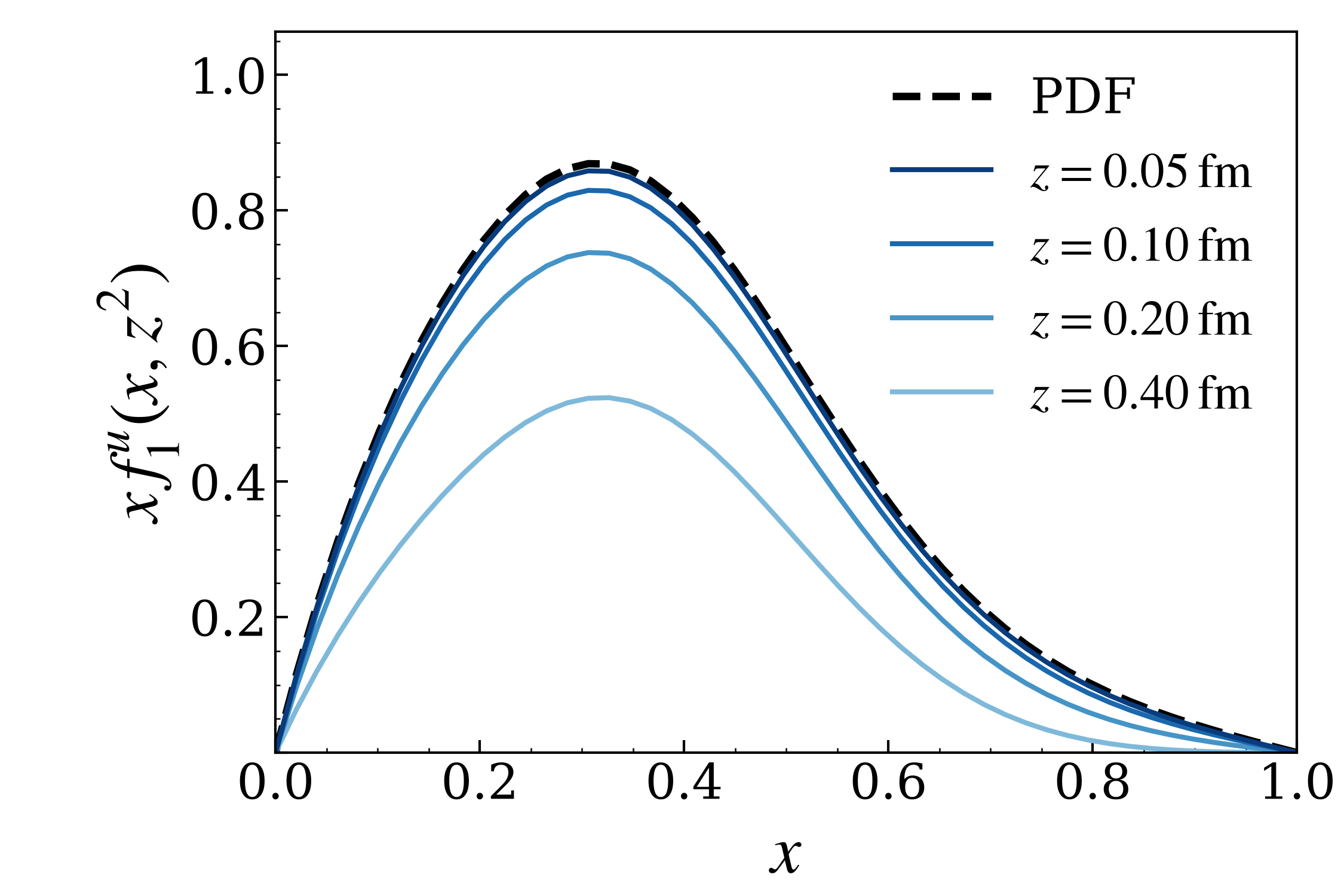}\\[1ex]
        \includegraphics[width=\linewidth]{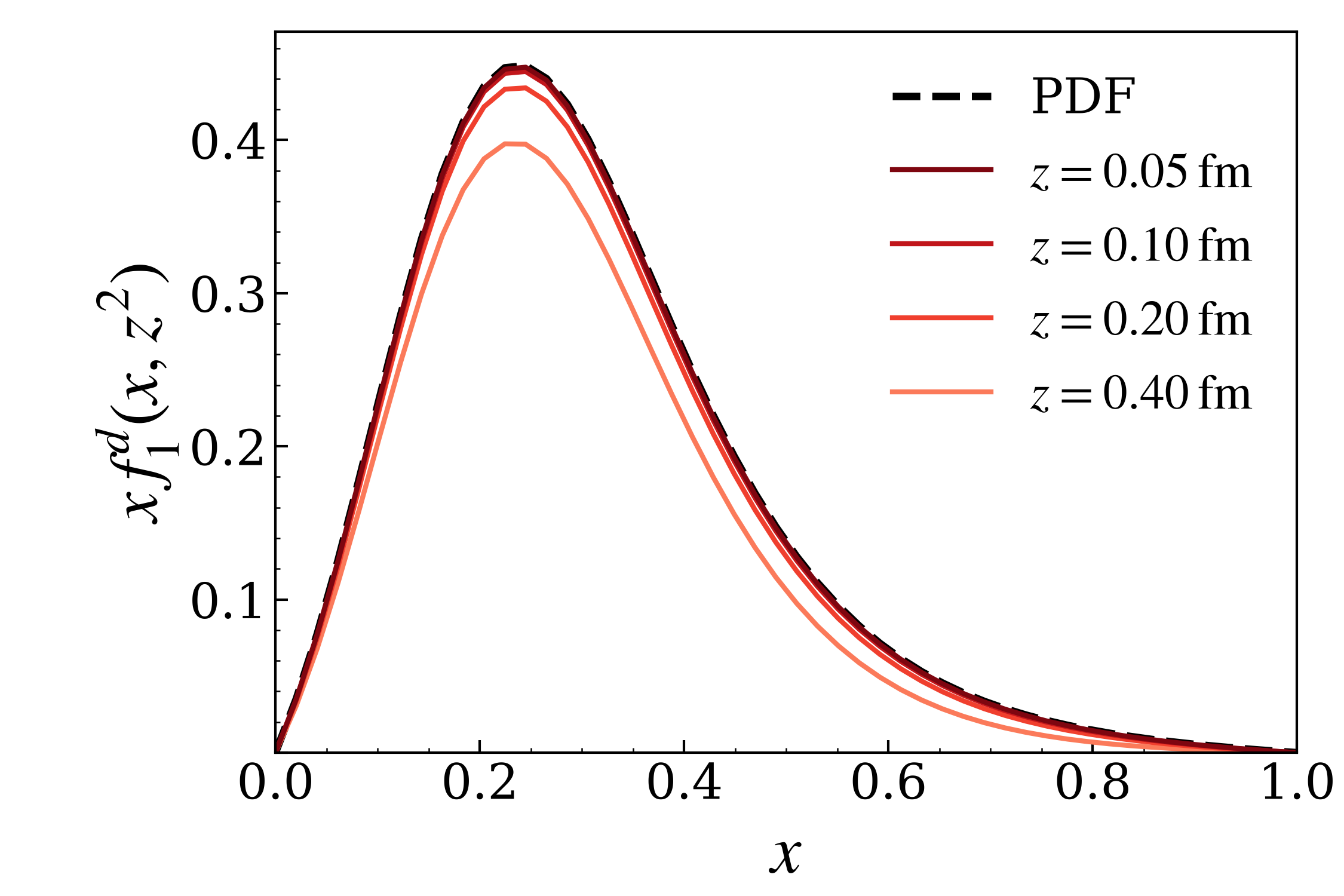}
        \caption{Unpolarized}
        \label{fig:unpol_ppdf}
    \end{subfigure}\hfill
    \begin{subfigure}[t]{0.32\textwidth}
        \centering
        \includegraphics[width=\linewidth]{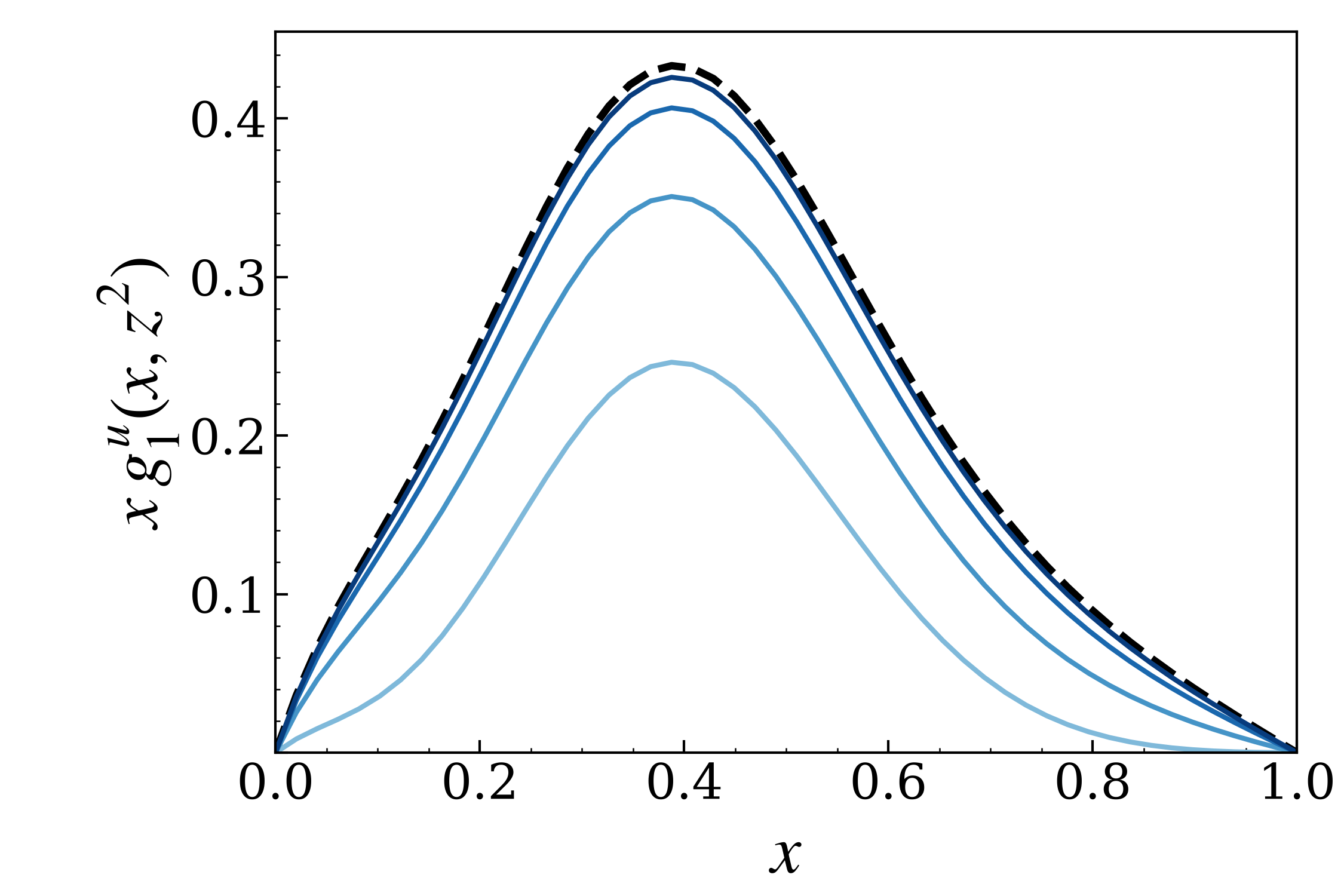}\\[1ex]
        \includegraphics[width=\linewidth]{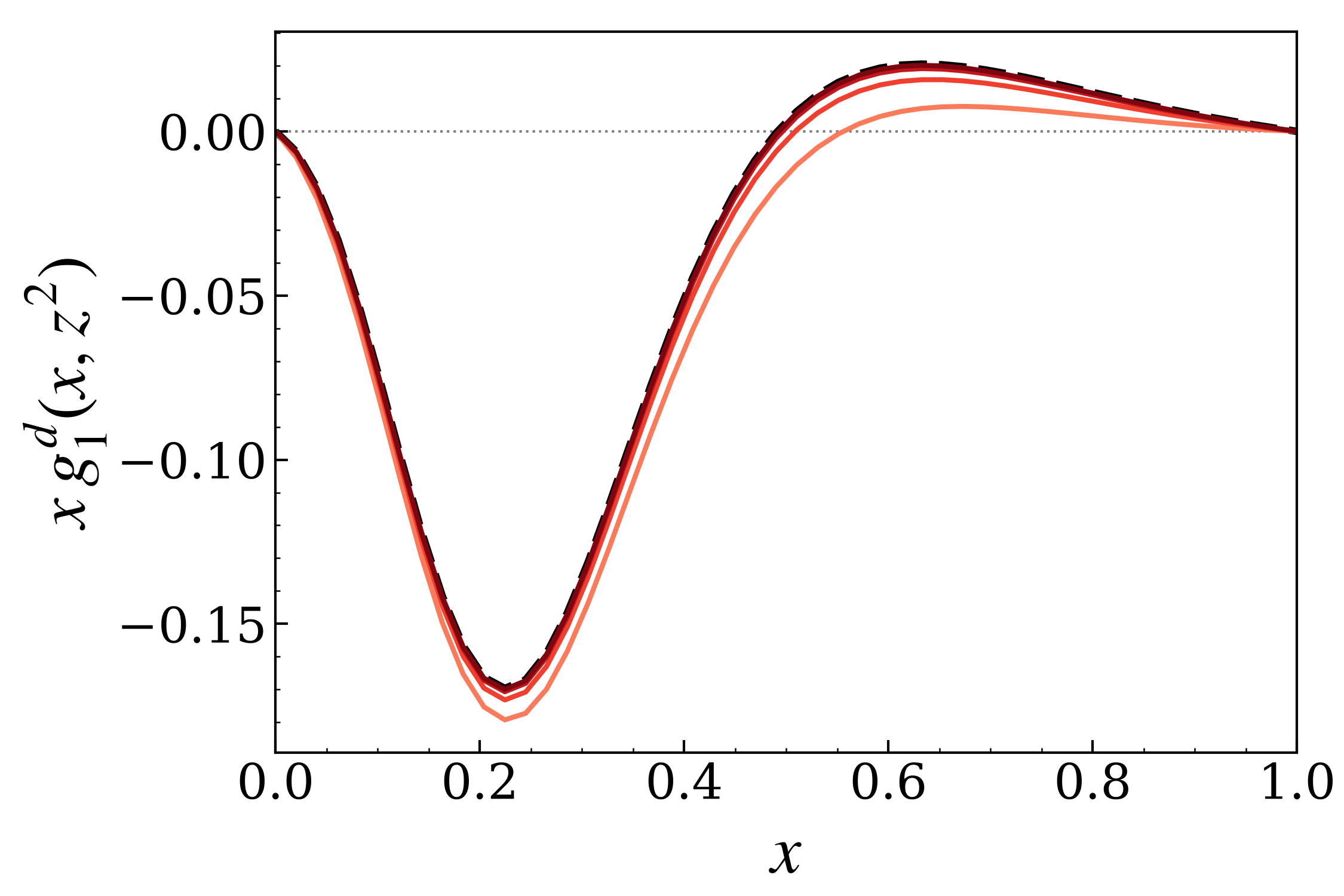}
        \caption{Helicity}
        \label{fig:hel_ppdf}
    \end{subfigure}\hfill
    \begin{subfigure}[t]{0.32\textwidth}
        \centering
        \includegraphics[width=\linewidth]{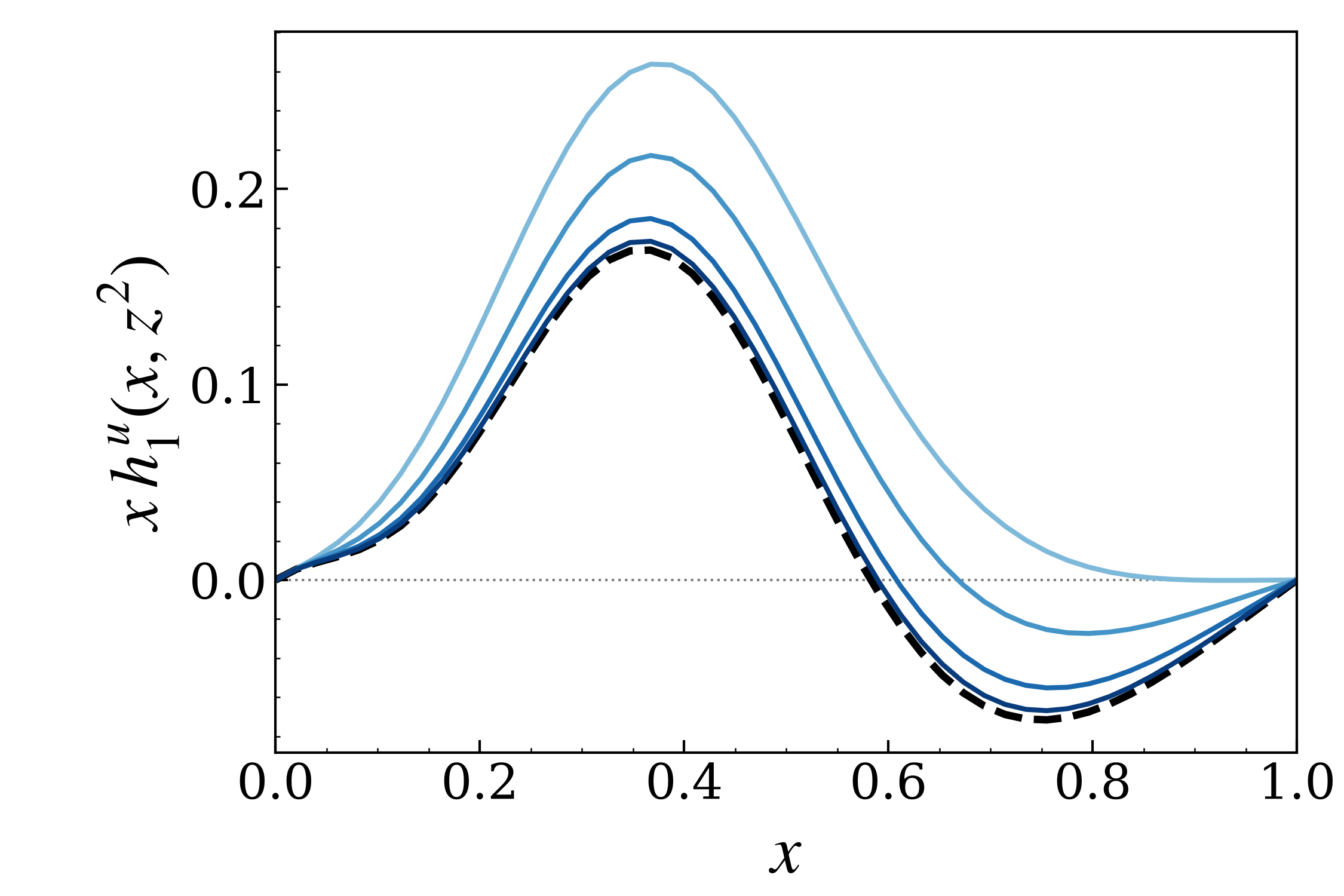}\\[1ex]
        \includegraphics[width=\linewidth]{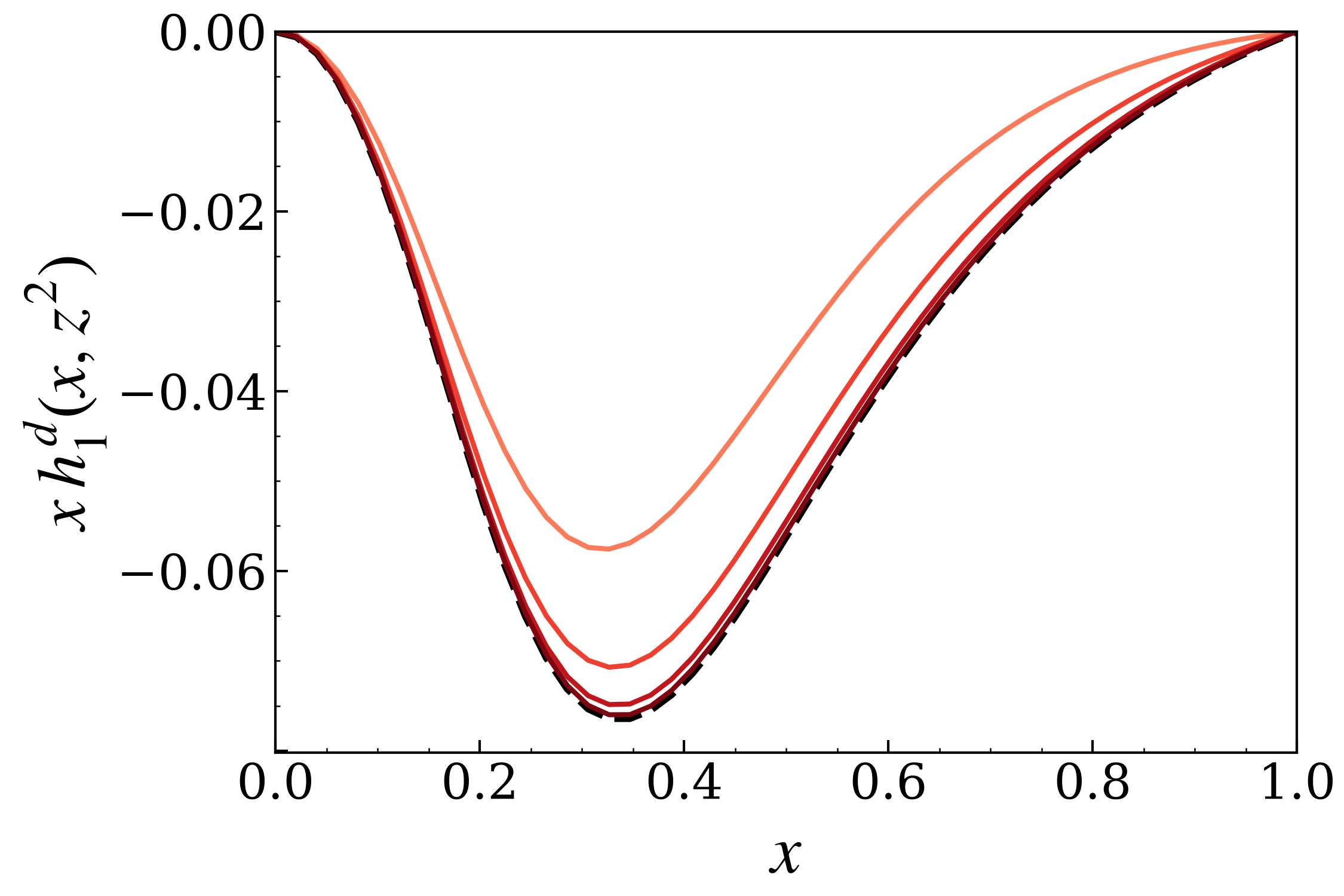}
        \caption{Transversity}
        \label{fig:trans_ppdf}
    \end{subfigure}
    \caption{The PDF and pseudo-PDF for the up quark (top row) and down quark (bottom row) in the Spectator Diquark Model, for the unpolarized, helicity, and transversity channels.}
    \label{fig:ppdfs_all}
\end{figure*}

\subsubsection{Transversity Distributions}

The transversity distributions are obtained with the Dirac matrix $\Gamma=\gamma^{+}\gamma^i \gamma^5$, where $i= 1, 2$ is one of the two transverse directions. The corresponding correlator projection is not parameterized solely by the transversity TMD $h_1$. In general, it also contains contributions from the pretzelosity TMD $h_{1T}^\perp$, the $h_{1L}^\perp$ TMD, and the Boer–Mulders TMD $h_1^\perp$ \cite{Bacchetta_2007}. The Boer–Mulders function vanishes in this model, while the contribution proportional to $h_{1L}^\perp$ vanishes for a purely transversely polarized nucleon. Consequently, neither contributes to the subsequent calculations. The pretzelosity contribution remains, however, and must be accounted for when extracting transversity. For a fully polarized nucleon with its transverse spin aligned with the projection direction, the surviving terms are
\begin{align}
  h_1 (x,k_\perp^2) + \frac{k_\perp^2\cos 2\phi}{2M^2}\,h_{1T}^\perp(x,k_\perp^2),
\end{align}
where the first term is the transversity TMD and the second is the pretzelosity contribution. Here, $\phi$ is the azimuthal angle from the nucleon's transverse spin, so that $k \cdot S = - k_\perp \cos \phi$. The transversity piece can be isolated by averaging over angles, since $\int_0^{2\pi} d\phi \cos 2 \phi = 0$, or equivalently by averaging over the two orthogonal transverse polarizations in the numerator algebra. In our calculation, we fix a transverse polarization so that $\Gamma = \gamma^+ \gamma^\perp \gamma^5$ and then integrate over angles. 

With this in mind, the transversity numerators take the form 
\begin{align}
    N_{h^s_1} &= \bar u (\slashed{k}+m) \gamma^+ \gamma^\perp \gamma_5 (\slashed{k}+m) u,
    \\ 
    N_{h^a_1} &= \frac{1}{2} \bar u \gamma^\mu \gamma_5 (\slashed{k}+m) \gamma^+ \gamma^\perp \gamma_5 (\slashed{k}+m) \gamma^\nu \gamma_5 u d_{\mu\nu}.
\end{align}
Like the helicity case, there is no spin averaging here, and so we keep the spin dependent term $\slashed{S}_T$, where the nucleon is now transversely polarized. Explicitly, 
\begin{align}
    N_{h^s_1} &= \frac{1}{2} \text{Tr} \big[ (\slashed{k}+m) \gamma^+ \gamma^\perp \gamma_5 (\slashed{k}+m) \notag 
    \\ 
    & \hspace{9em} \times (\slashed{P} + M) (1 + \gamma_5 \slashed{S}_T) \big],
    \\ 
    N_{h^a_1} &= \frac{1}{4} \text{Tr} \big[ \gamma^\mu \gamma_5 (\slashed{k}+m) \gamma^+ \gamma^\perp \gamma_5 (\slashed{k}+m) \gamma^\nu \gamma_5  \notag 
    \\ 
    & \hspace{8em} \times (\slashed{P} + M) (1 + \gamma_5 \slashed{S}_T) \big] d_{\mu\nu}.
\end{align}

In the scalar channel, this reduces to 
\begin{align}
    N_{h^s_1} = 2 P^+\big((m+xM)^2-k_\perp^2\cos2\phi\big),
\end{align}
where again we have fixed $k^+ = x P^+$. The pure transversity piece of the TMD is
\begin{align}
    h^s_1 (x, k_\perp^2) &= \frac{g_s^2}{4\pi} \int dk^- \ \delta ((P-k)^2 - M_s^2)
    \notag
    \\ & \times  \frac{1}{2\pi} \, \int_0^{2\pi} d\phi \frac{2 P^+\big((m+xM)^2-k_\perp^2\cos2\phi\big)}{(k^2 - \Lambda_s^2)^4},
\end{align}
which gives
\begin{eqnarray}
h^s_1 (x,k_\perp^2)
&=&\dfrac{g_s^2}{4 \pi} \, \dfrac{(1-x)^3(m+xM)^2}{(k_\perp^2+\Delta_s)^4}.
\end{eqnarray}

In the axial channel, there is no pretzelocity term so there is no need for angular averaging, and the resulting transversity TMD is 
\begin{eqnarray}
h^a_1 (x,k_\perp^2)
=-\dfrac{g_a^2}{2\pi}\, \dfrac{x(1-x)k_\perp^2}{(k_\perp^2+\Delta_a)^4} 
\end{eqnarray}

Integrating out the transverse momentum dependence, the scalar diquark contribution to the transversity PDF is given by
\begin{equation}
    h^s_1 (x) = \frac{g_s^2}{48 \pi^2} \frac{(1-x)^3}{\Delta_s^3}  (m+xM)^2
\end{equation}
and the axial-vector transversity diquark's is given by
\begin{equation}
    h^a(x) = - \frac{g_a^2}{48 \pi^2} \frac{x(1-x)}{\Delta_a^2}\,.
\end{equation}

Lastly, the transversity pseudo-PDFs follow from the TMDs using the same Fourier transform identity. In the scalar channel, 
\begin{align}
    h^s_1 (x, z^2) = \frac{g_s^2}{384 \pi^2} \frac{(1-x)^3 (m+xM)^2}{\Delta_s^3} \eta_s^3 K_3 (\eta_s),
\end{align}
and in the axial-vector case
\begin{align}
    h^a_1 (x, z^2) = - \frac{g_a^2}{192 \pi^2} \frac{x(1-x)}{\Delta_a^2} \Big[ 6 \eta_a^2 K_2 (\eta_a) - \eta_a^3 K_3 (\eta_a) \Big].
\end{align}
As in the unpolarized and helicity distributions, a leading order small argument expansion of the $K_\nu$'s reproduces the PDFs exactly.  

\begin{figure*}[ht]
    \centering
    \begin{subfigure}[t]{0.32\textwidth}
        \centering
        \includegraphics[width=\linewidth]{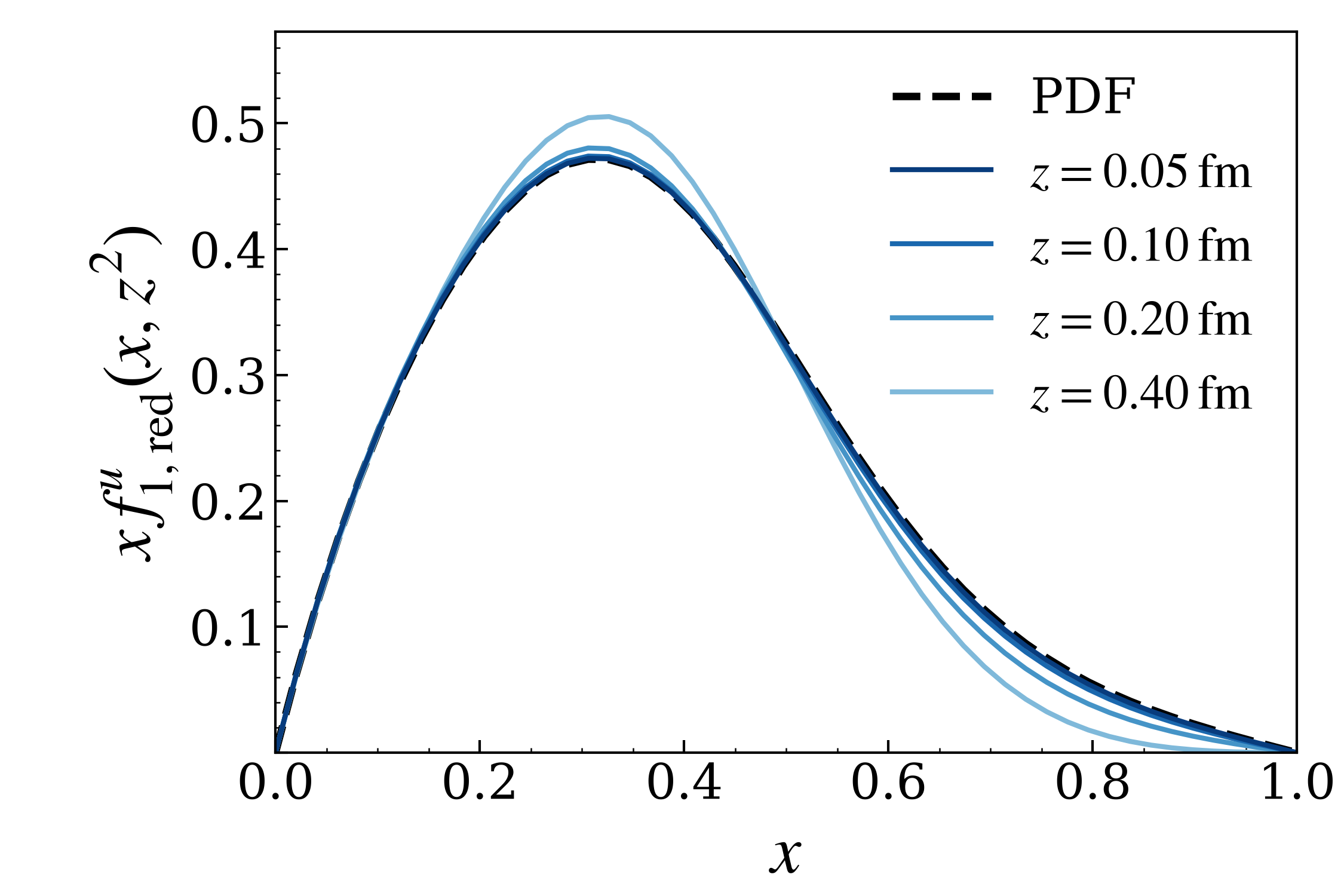}\\[1ex]
        \includegraphics[width=\linewidth]{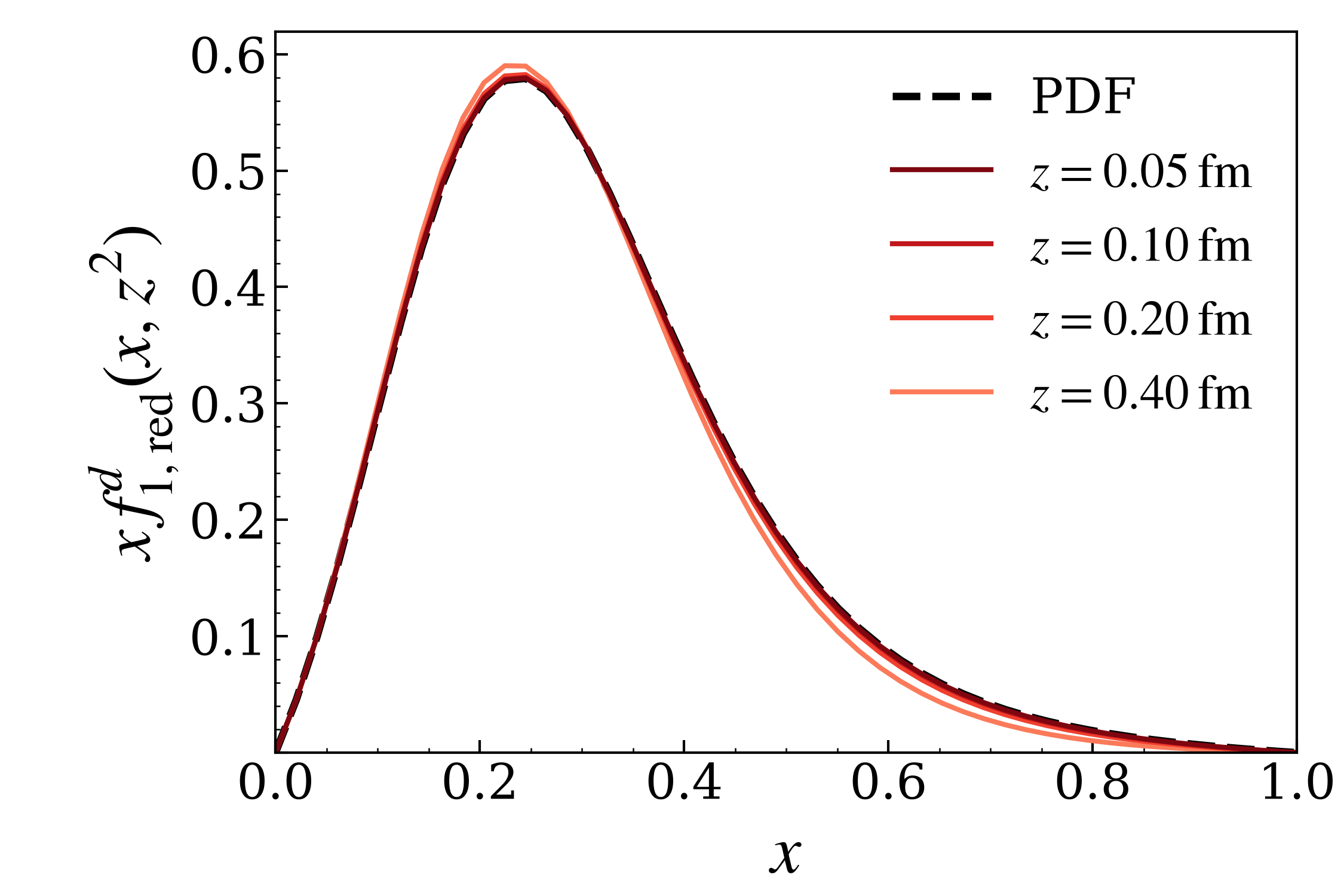}
        \caption{Unpolarized}
        \label{fig:unpol_ratio_ppdf}
    \end{subfigure}\hfill
    \begin{subfigure}[t]{0.32\textwidth}
        \centering
        \includegraphics[width=\linewidth]{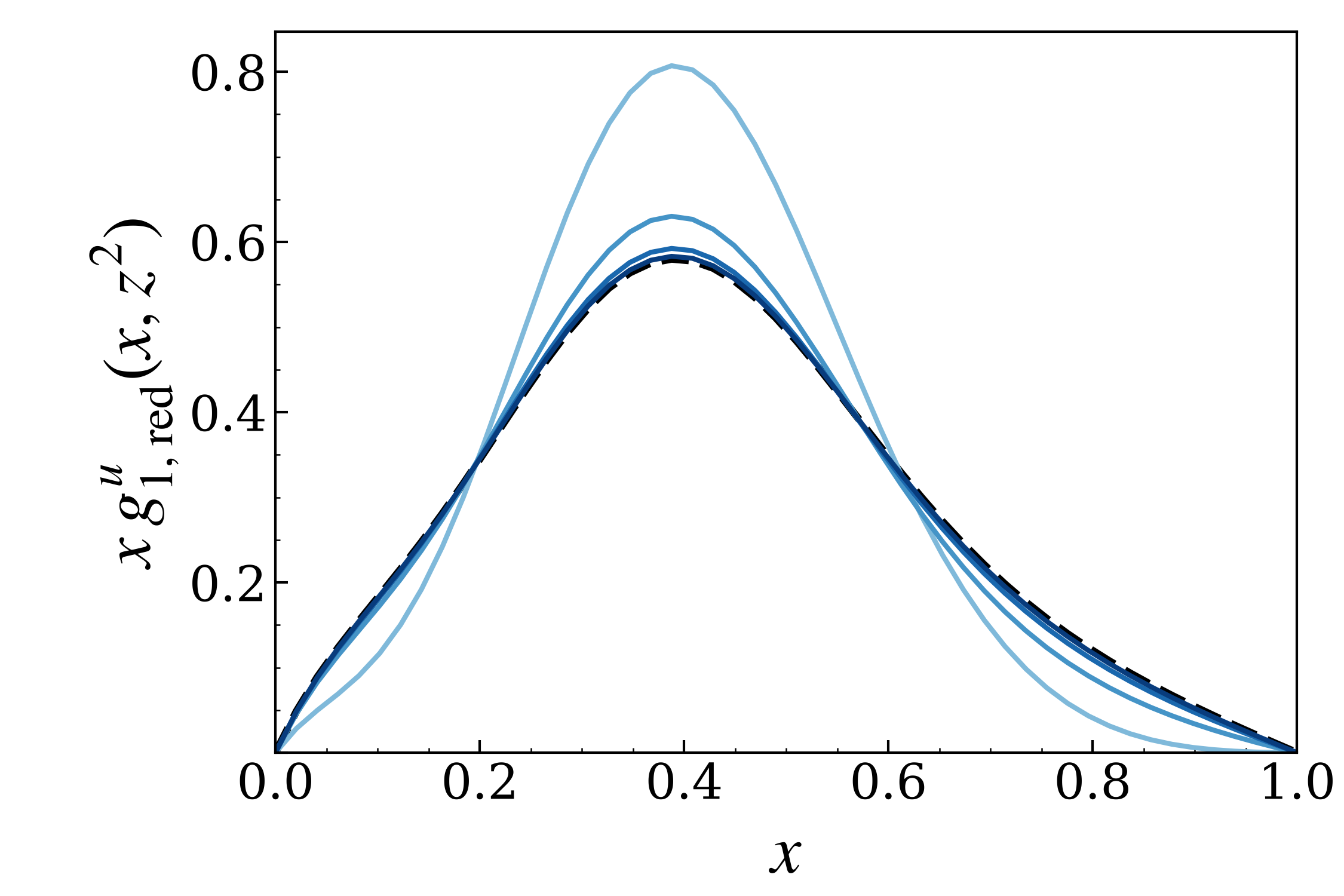}\\[1ex]
        \includegraphics[width=\linewidth]{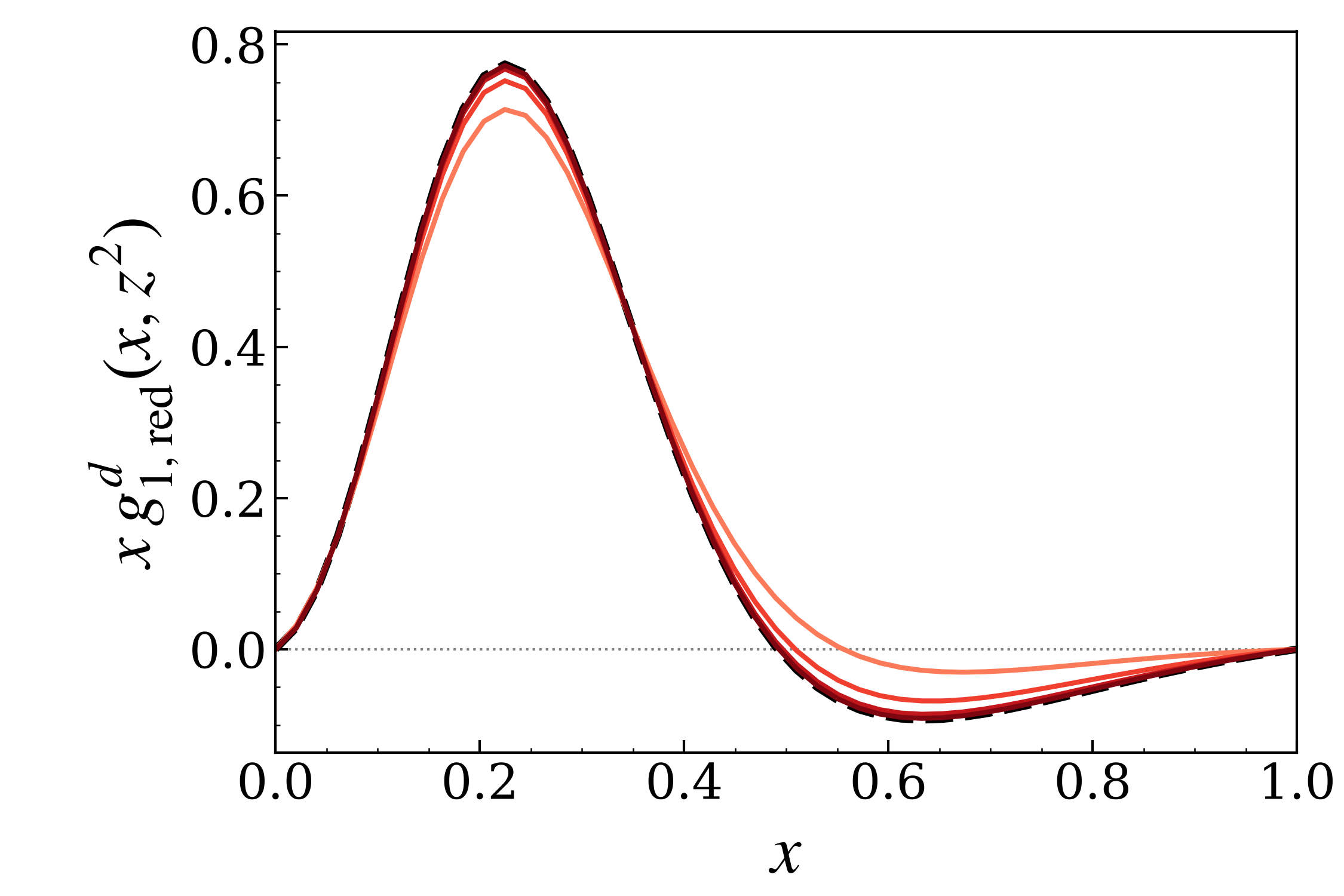}
        \caption{Helicity}
        \label{fig:hel_ratio_ppdf}
    \end{subfigure}\hfill
    \begin{subfigure}[t]{0.32\textwidth}
        \centering
        \includegraphics[width=\linewidth]{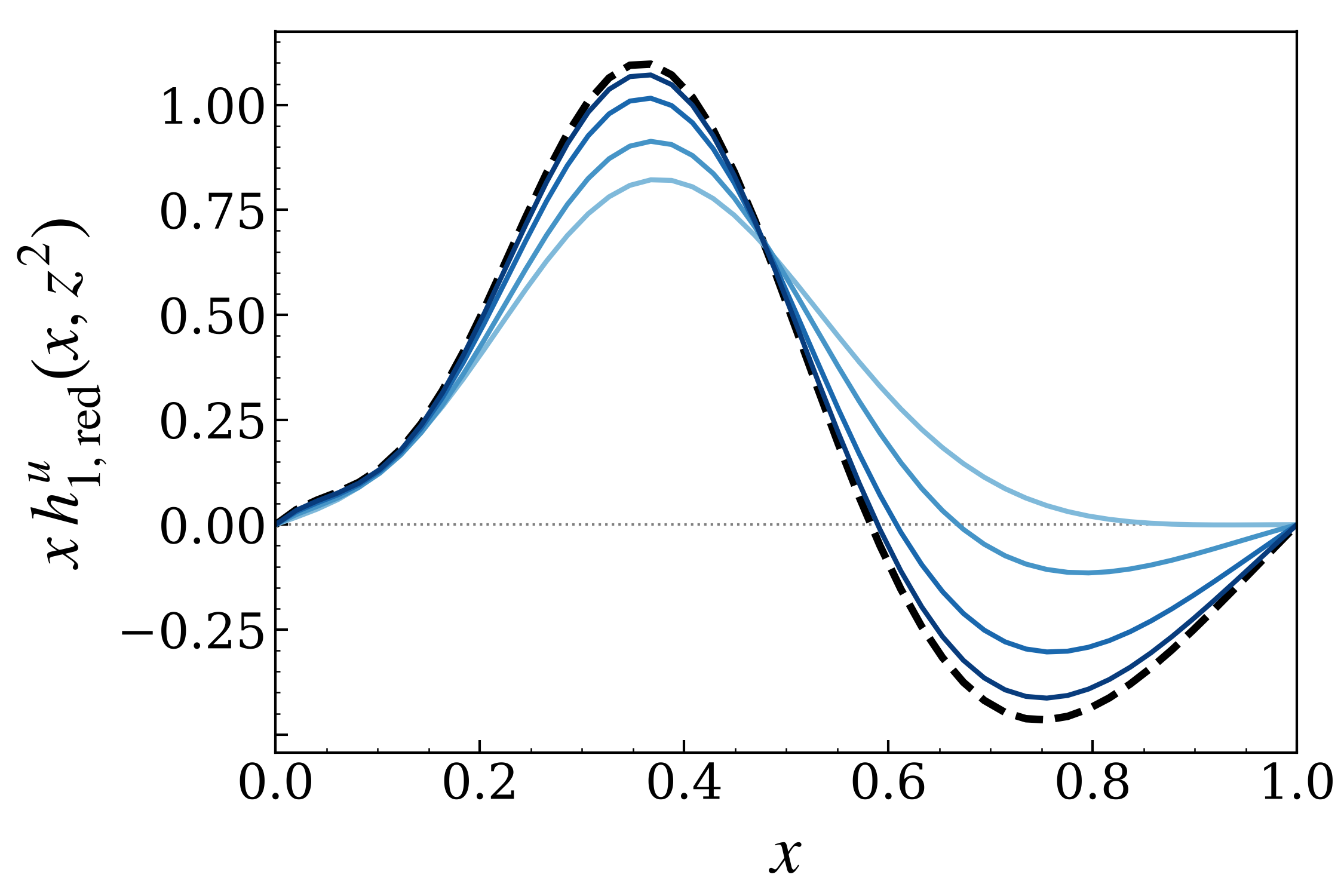}\\[1ex]
        \includegraphics[width=\linewidth]{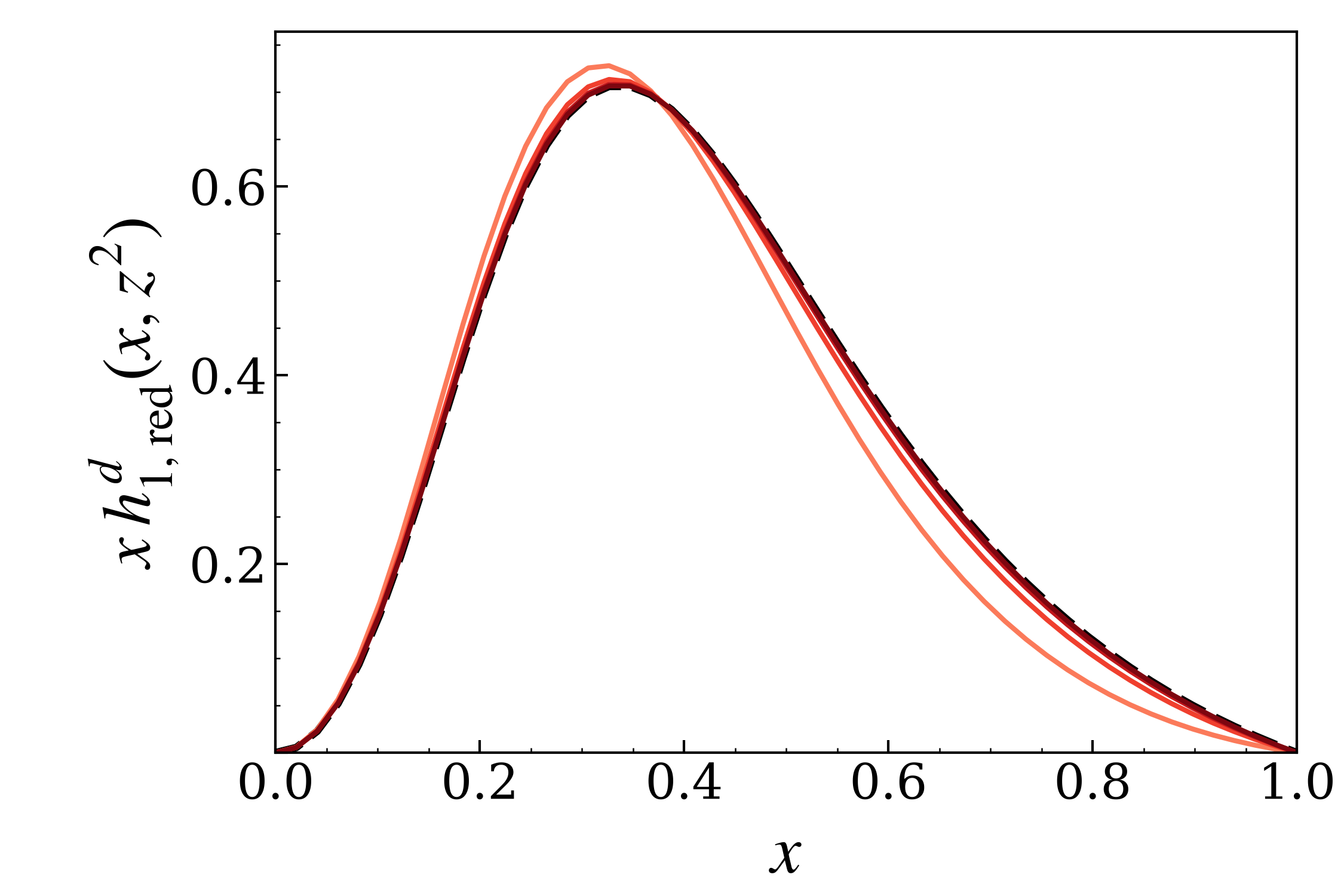}
        \caption{Transversity}
        \label{fig:trans_ratio_ppdf}
    \end{subfigure}
    \caption{The reduced PDF and reduced pseudo-PDF for the up quark (top row) and down quark (bottom row) in the Spectator Diquark Model, for the unpolarized, helicity, and transversity channels.}
    \label{fig:ratio_ppdfs_all}
\end{figure*}

\begin{figure*}[ht]
    \centering
    \begin{subfigure}[t]{0.32\textwidth}
        \centering
        \includegraphics[width=\linewidth]{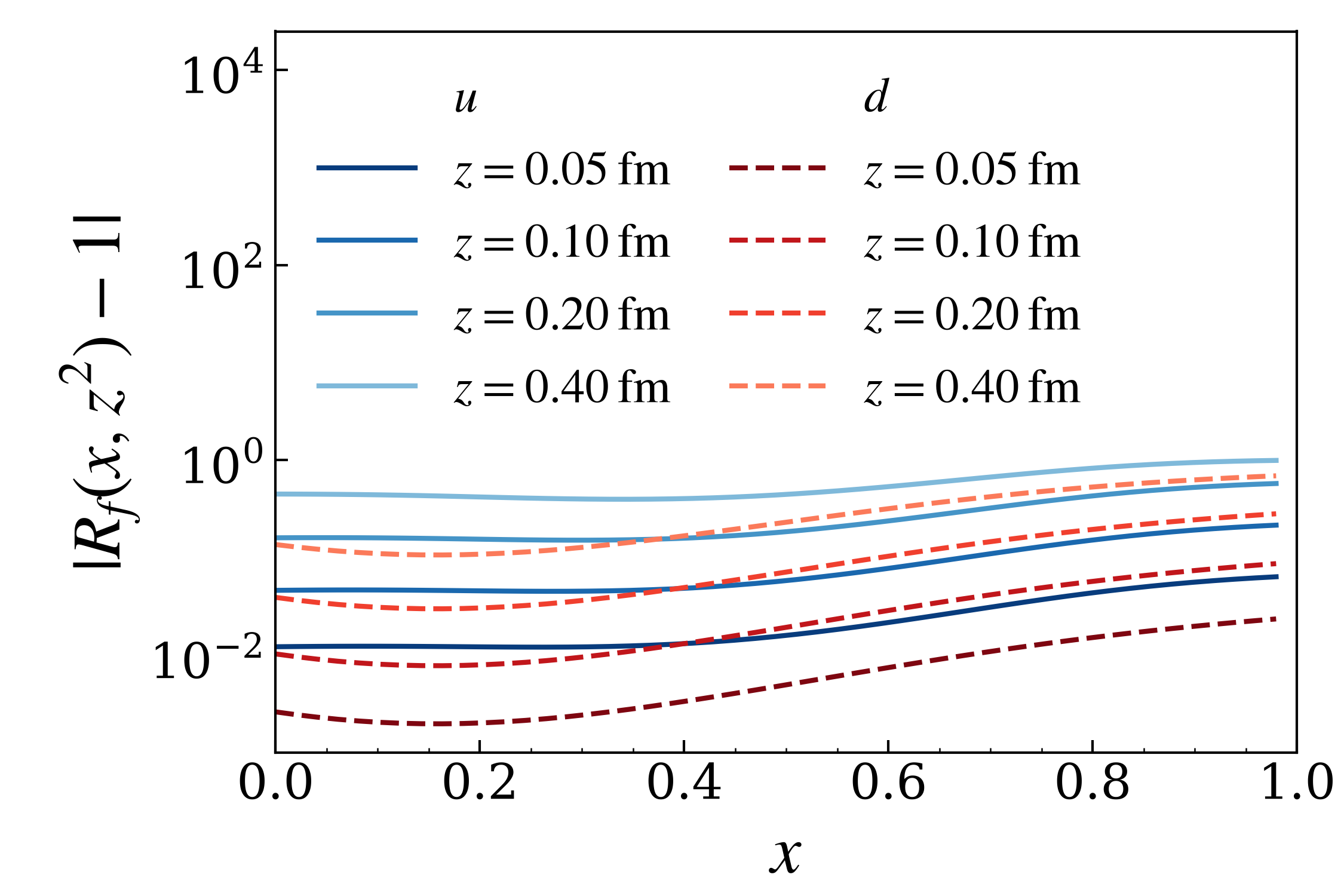}
        \includegraphics[width=\linewidth]{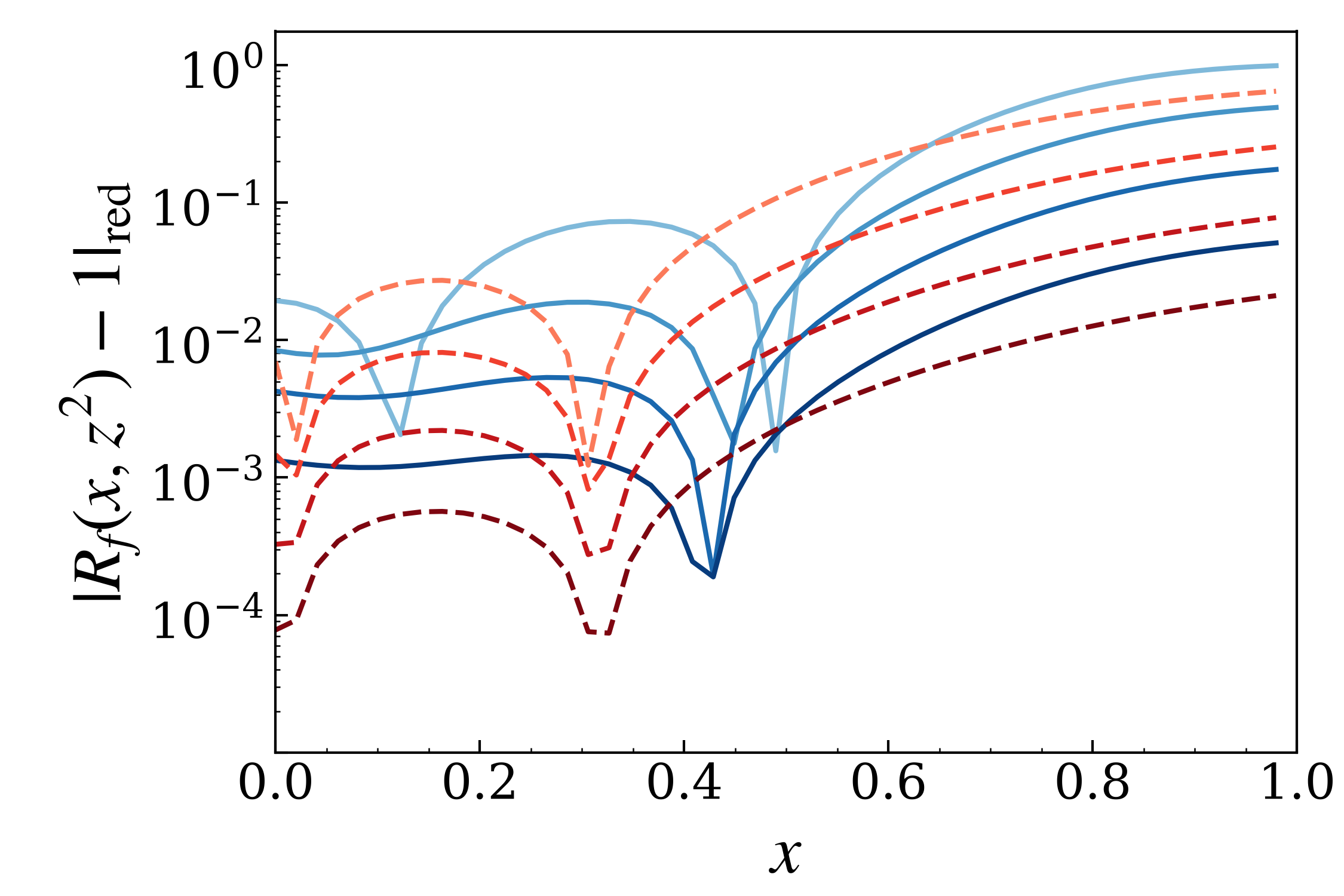}
        \caption{Unpolarized}
        \label{fig:unpol_comparison}
    \end{subfigure}\hfill
    \begin{subfigure}[t]{0.32\textwidth}
        \centering
        \includegraphics[width=\linewidth]{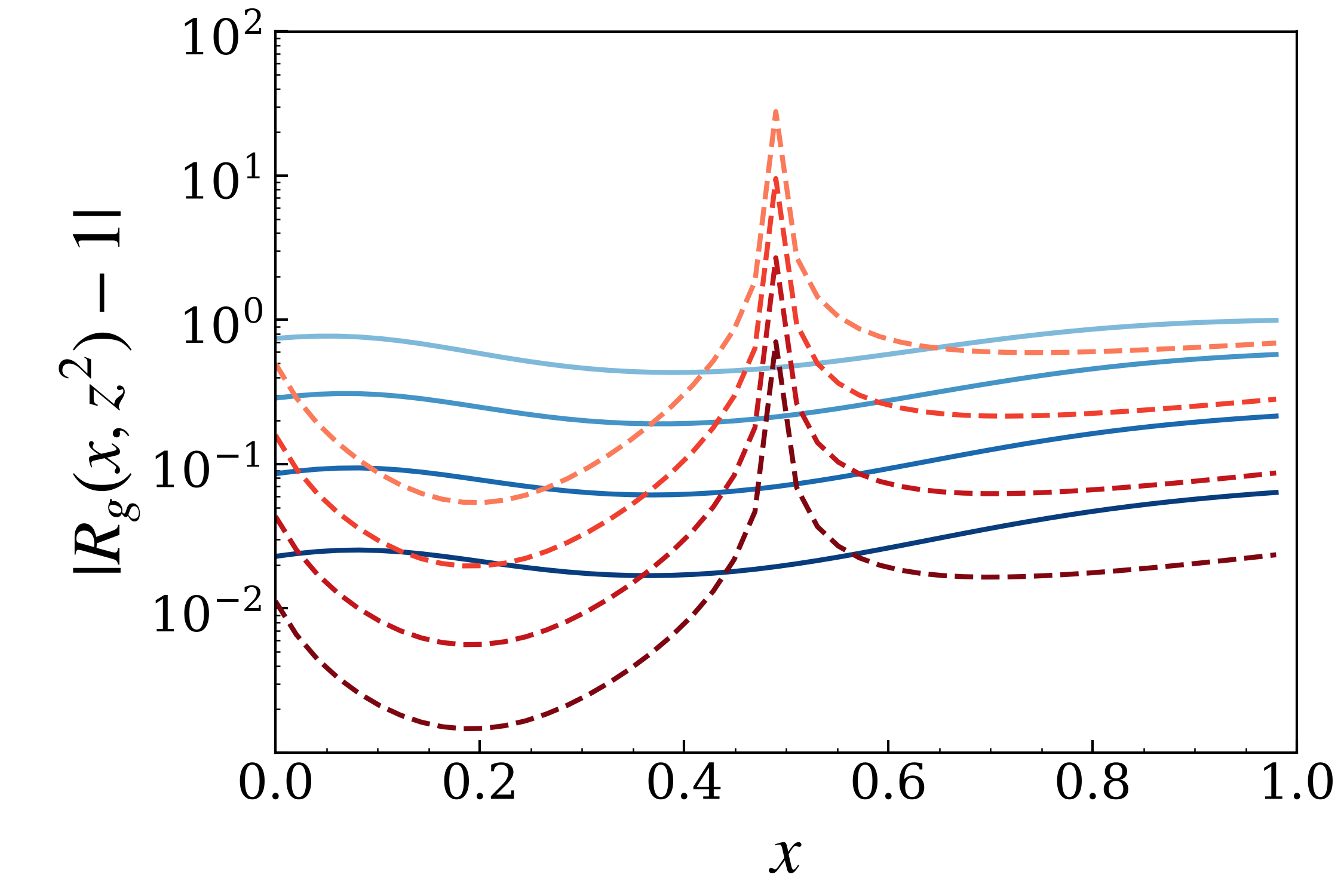}
        \includegraphics[width=\linewidth]{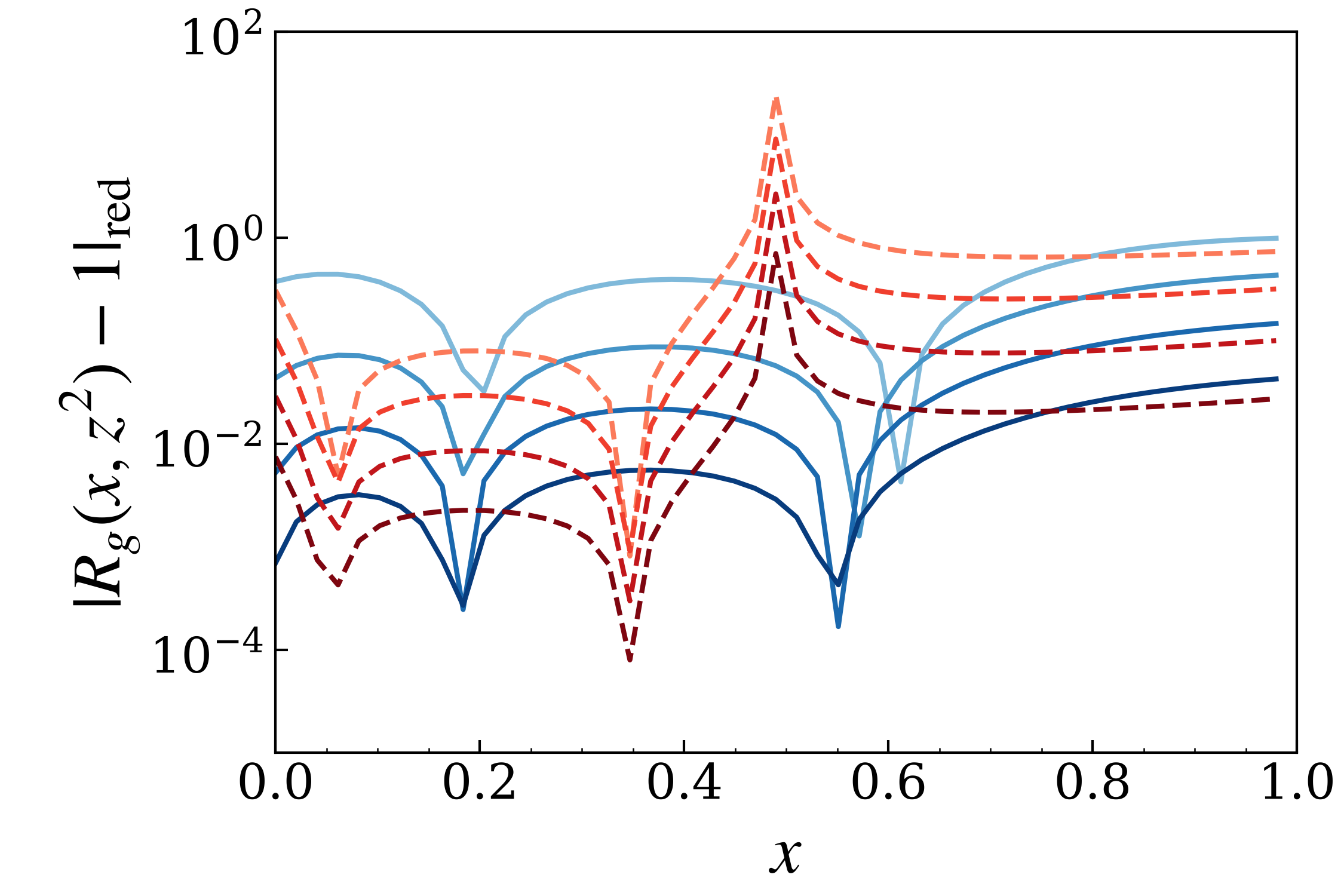}
        \caption{Helicity}
        \label{fig:hel_comparison}
    \end{subfigure}\hfill
    \begin{subfigure}[t]{0.32\textwidth}
        \centering
        \includegraphics[width=\linewidth]{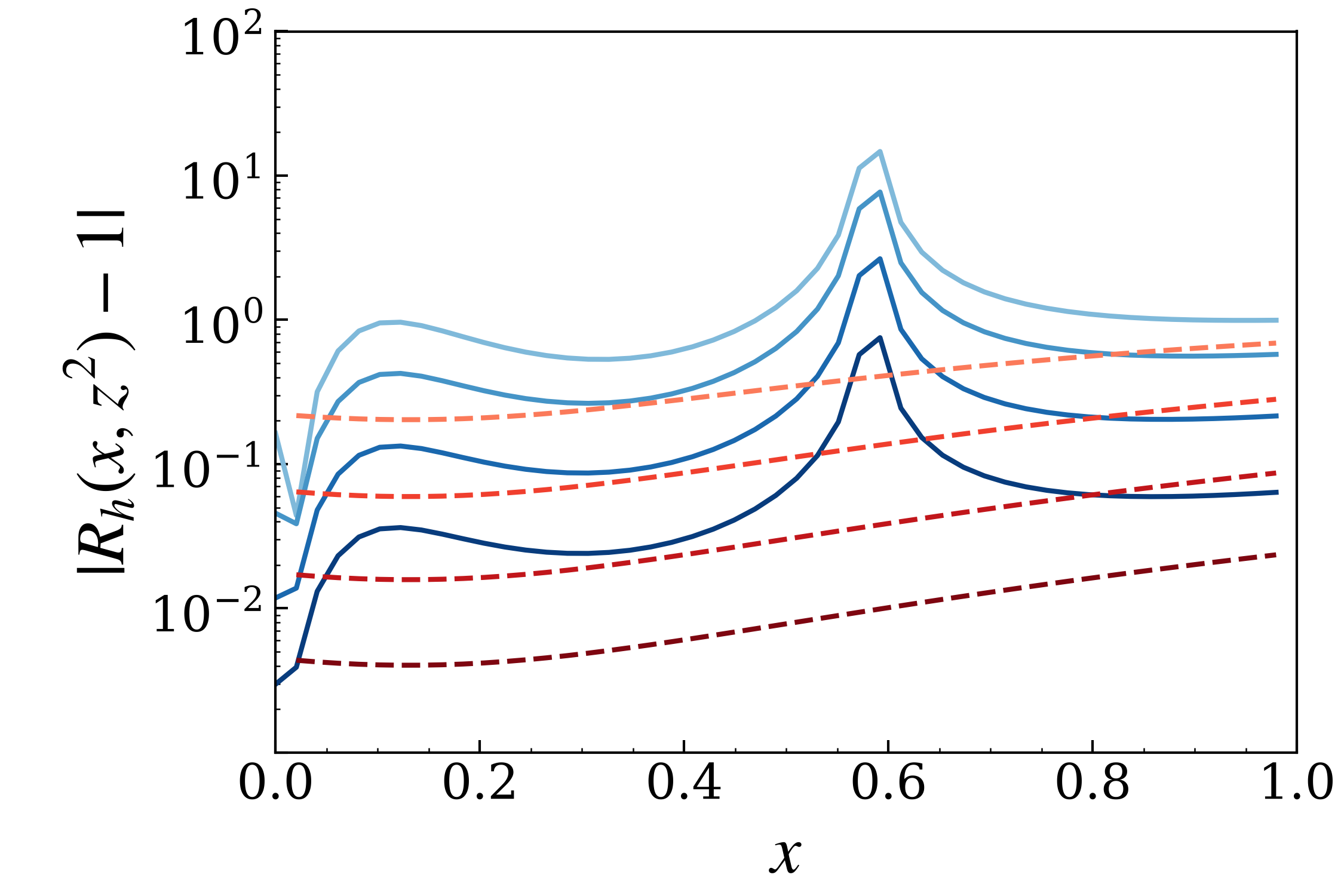}\\[1ex]
        \includegraphics[width=\linewidth]{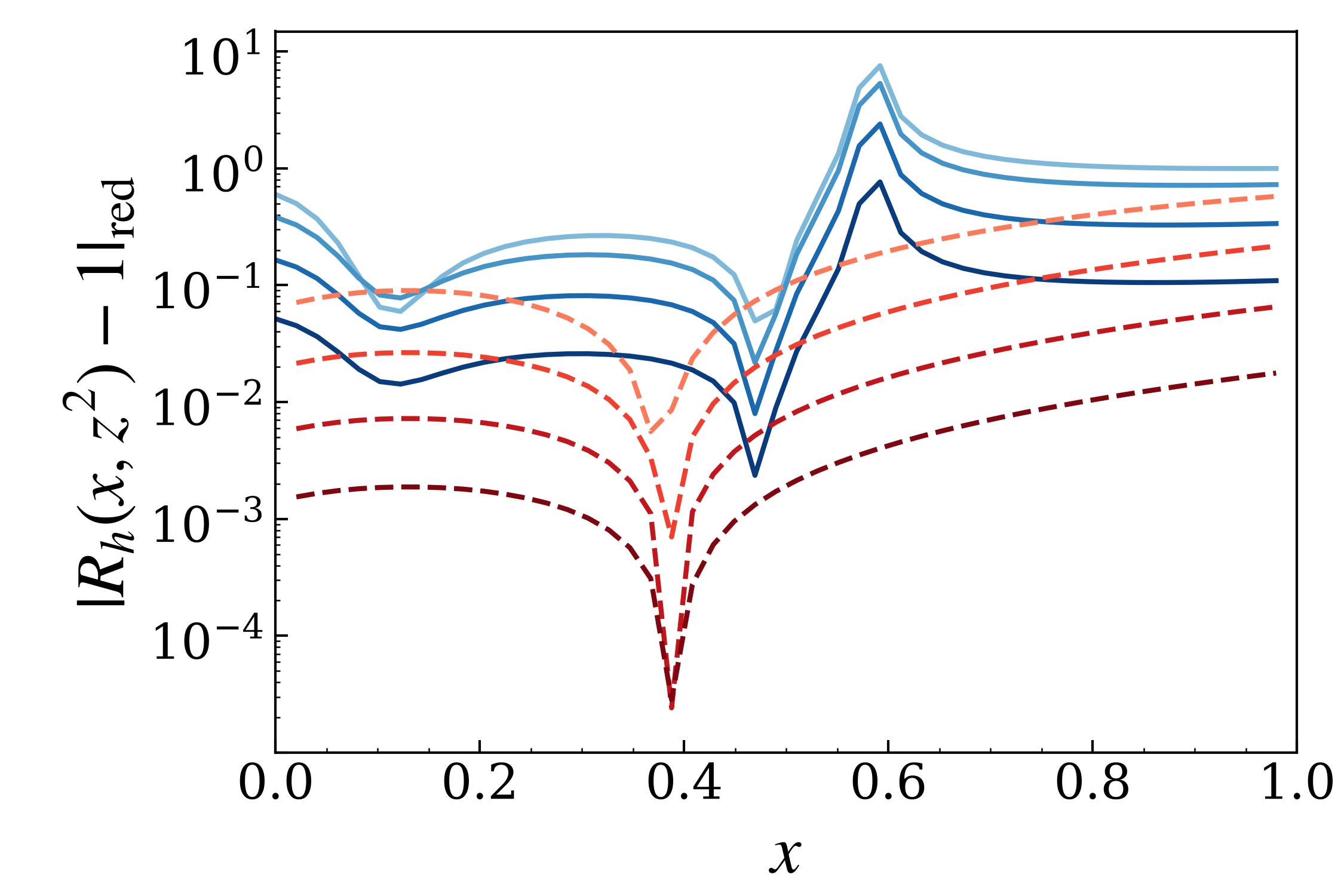}
        \caption{Transversity}
        \label{fig:trans_comparison}
    \end{subfigure}
    \caption{The percent deviation of the pseudo-PDF from the PDF (top row) and of the reduced pseudo-PDF from the reduced PDF (bottom row), for the unpolarized, helicity, and transversity channels. In each panel the solid line is the up quark and the dashed line is the down quark. The colors represent the same separations as in Figs.~\ref{fig:unpol_ppdf}, \ref{fig:hel_ppdf}, and \ref{fig:trans_ppdf}, respectively.}
    \label{fig:comparison_all}
\end{figure*}

\section{Numerical Rates of Convergence of Pseudodistributions}\label{sec:numerical}

In order to study the expected size of large $z^2$ behavior in QCD, we use the spectator diquark model as a surrogate theory. Following the procedure of Ref.~\cite{Bacchetta:2008af}, the interaction strengths $g_{s,a}$ are set by normalizing the scalar and axial contributions to the PDF to be 1. The flavors are separated in a parameterization of the form 
\begin{equation}
    f_u = c_s^2 f^s_u + c^2_a f_u^a \  , \qquad f_d = {c'}_{a'}^2 f_d^{a'} \ ,
\end{equation}
where $f_{u,d}^{a}$ and $f_u^s$ are contributions to the two flavors.  Their central values of the individual model parameters ($M_{s, a, a'}, \Lambda_{s, a, a'} $) and relative weights ($c_{s, a, a'}$)  in each channel are taken from Table I of Ref.~\cite{Bacchetta:2008af}. The same parameterization and parameter values are used to construct the helicity and transversity PDFs and pseudo-PDFs. 

When using this parameterization, we note that it is not guaranteed to satisfy either momentum or number sum rules. This is a reasonable compromise purposefully taken by Ref.~\cite{Bacchetta:2008af}, who show that they both could not be simultaneously fixed. Pseudodistributions also follow the same set of sum rules in the leading twist limit. 

In many pseudo-PDF calculations, power corrections are canceled by instead studying the ``reduced'' pseudodistribution~\cite{Radyushkin:2017cyf,Orginos:2017kos} obtained by taking the ratio of the pseudo-PDF to its integral, related to these sum rules. Equivalently, this is also done by taking the ratio of the pseudo-ITD with itself at $\nu=0$:
\begin{align}
    \mathfrak{M}^{[\Gamma]} (\nu, z^2) = \frac{\mathcal{M}^{[\Gamma]} (\nu, z^2)}{\mathcal{M}^{[\Gamma]} (0, z^2)}.
\end{align}
These reduced pseudo-PDF ratios can be factorized to the PDF just like the pseudo-PDF if the PDF satisfies the sum rules that fix the normalization. In the following, we study the comparison of the pseudo-PDF and the PDF, and the comparison of the reduced pseudo-PDF and the reduced PDF, in order to see the rate of convergence for $z^2$ values realistic to modern lattice QCD computation.

Figs.~\ref{fig:unpol_ppdf}-\ref{fig:trans_ppdf} shows the unpolarized, helicity, and transversity PDFs compared to their respective pseudo-PDFs. The pseudo-PDFs are plotted from a distance typical of a single lattice fine spacing $\sim$ 0.05 fm to a relatively long distance scale beyond where perturbation theory of QCD would have been reliable $z\sim 0.4$ fm. The results clearly converge as the separations decrease, though the down quark appears to have smaller $z^2$ dependence compared to the up quarks. 

It was shown as early as 2011 in Ref~\cite{Musch:2010ka} that the reduced pseudo-ITD has small controlled $z^2$ dependence even out to very large separations such as 2 fm. The reduced pseudo-PDF is shown in Figs.~\ref{fig:unpol_ratio_ppdf}-\ref{fig:trans_ratio_ppdf} and the deviations of both the up and down quark from the light-cone behavior have significantly reduced.

Figs.~\ref{fig:unpol_comparison}-\ref{fig:trans_comparison} shows the relative error with the ratio $R(x,z^2) = f(x,z^2)/f(x)$, and similarly for the other distributions. The percent deviation between the pseudo-PDF and PDF is generally reduced by about an order of magnitude by utilizing the reduced distribution. The normalized reduced distributions frequently cross the PDF leading to a vanishing of this measure of deviation. Generally this relative error is greatest where the PDF is smallest, i.e. $x>0.6$, while absolute differences do show vanishing deviation in the large $x$ limit. This exacerbates particularly the regions where the PDF crosses 0.

For the separations of $z\leq0.4$ fm, the deviation due to power corrections typically $\mathcal{O}(10\%)$ at worst and rarely reaches $\mathcal{O}(100\%)$, except where the PDF is getting small or even vanishing and the absolute deviation remains small. At scales obtainable with state-of-the-art ensembles, the relative deviation for the short distances can be expected to be $\mathcal{O}(1-10\%)$ for reduced pseudo-PDFs which trend to the light-cone in a smooth manner. Even with $z=0.4$ fm these power corrections are smaller than, or at worst the same size as, the typical relative errors from extrapolation biases expected from closure tests~\cite{Karpie:2019eiq, Alexandrou:2020tqq, DelDebbio:2020rgv, Candido:2024hjt, Dutrieux:2024rem, Dutrieux:2025jed, Xiong:2025obq, Chu:2025jsi} given the limited extent in Ioffe time of practical modern calculations.

\begin{figure}[!t]
    \centering
    \includegraphics[width=0.8\linewidth]{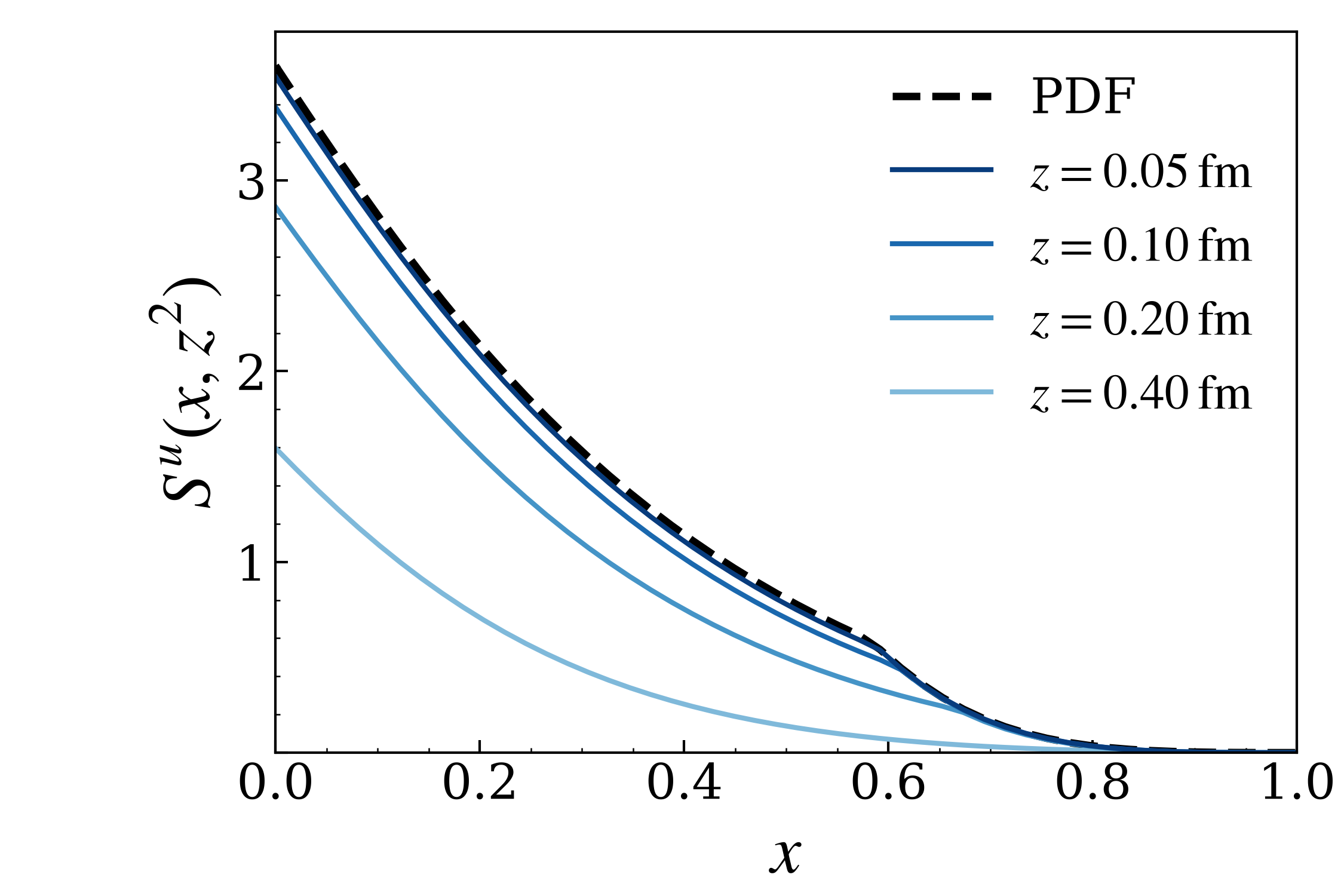}
    \includegraphics[width=0.8\linewidth]{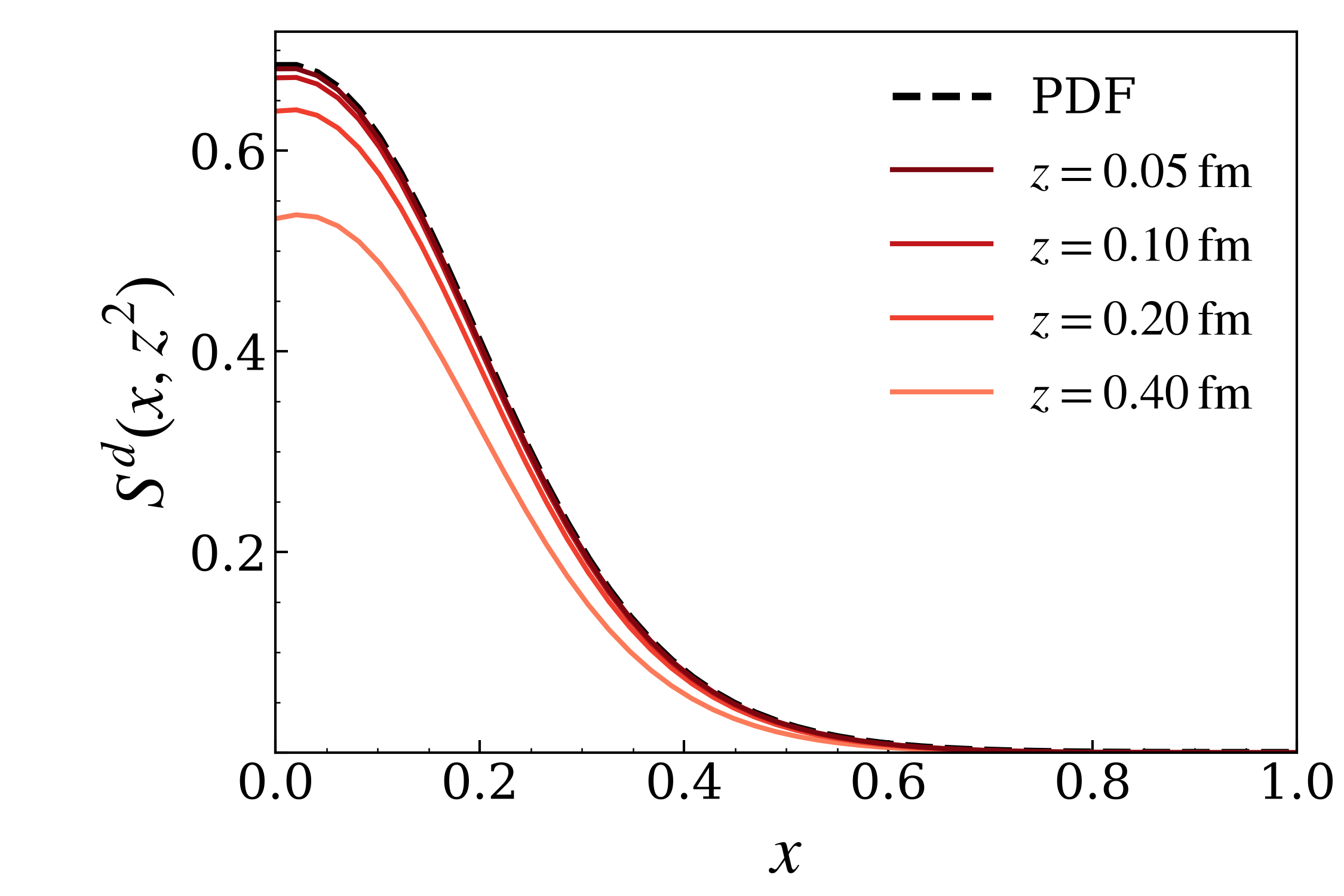}
    \caption{The Soffer bound for the up quark (top) and down quark (bottom) in the Spectator Diquark Model.}
    \label{fig:soffer}
\end{figure}

We also investigate the Soffer positivity bound for our $u$- and $d$-quark pseudo-PDFs. At twist-2, the PDFs are number densities, so the quark-nucleon helicity density matrix must be positive \cite{Soffer_1995}. In terms of the PDFs, this requires 
\begin{align}
    S (x) \equiv \frac{1}{2} [f_1 (x) + g_1(x)] - |h_1 (x)| \geq 0.
\end{align}
As was done for the quasi-PDFs in Ref.~\cite{Gamberg:2014zwa}, we investigate whether or not this positivity is satisfied by the pseudo-PDFs, that is if
\begin{align}
\label{eq:soffer_ppdf}
     S (x, z^2) \equiv \frac{1}{2} [f_1 (x, z^2) + g_1(x, z^2)] - |h_1 (x, z^2)| \geq 0
\end{align}
at finite $z$. Fig.~\ref{fig:soffer} shows numerical results for $S(x, z^2)$ for several values of $z$. We see that the bound is satisfied across the support of $x$ in both the $u$ and $d$ channels. In both cases, the curves also approach the lightcone limit $S(x)$ as $z \to 0$, as expected. 

Though the positivity constraint is satisfied for these particular $z$ values, it is eventually violated in each channel as we move to larger separations. With our relatively simple closed forms of the pseudo-PDFs, we can check where this happens analytically. Constructing the pseudo-PDF combination in Eq.~\eqref{eq:soffer_ppdf}, it is straightforward to see that the scalar diquark contribution saturates the bound exactly, while the axial vector contribution can violate it at large $z$. Because the axial vector pseudo-PDFs enter both the $u$- and $d$-quark parametrizations, neither satisfy the bound beyond particular values of $z$. With the model parameters used here, the violations begin in the large-$x$ region for $z_u^* > 0.403$ fm and $z_d^* > 0.676$ fm. Beyond $z_u^* > 0.839$ fm and $z_d^* > 1.69$ fm, the Soffer bound is not satisfied at any $x$. These critical separations are comparable to or larger than the largest $z$ typically used in lattice pseudo-PDF extractions \cite{Bhat:2020ktg}. The violation of the bound is therefore not a concern for current lattice calculations, and the pseudo-PDFs remain valid densities over the practical $z$ range studied in this model.

\section{Conclusions}\label{sec:conc}

The internal parton structure of hadrons remains a significant question for particle physics. The momentum fraction distributions can be studied via the light-cone or off light-cone distributions, while only the latter can be calculated via first principles QCD, on the lattice. Pseudodistributions are an alternative to light-cone distributions with a systematic bias based upon the scale at which they are calculated, similar to the DIS scheme for PDFs at long distances or low energies~\cite{Diemoz:1987xu}.

The size of the long distance power corrections of the pseudo-PDF is estimated using the spectator diquark model. The model was tuned such that the quark and diquark properties mimic measured unpolarized and helicity distributions for up and down quarks~\cite{Bacchetta:2008af}. This model is used to predict the pseudo-PDF for the unpolarized, helicity, and transversity pseudo-PDFs for the same quark flavors.

The pseudo-PDF rapidly converges to the light-cone distribution with typically $\mathcal{O}(1-10\%)$ deviations even at exceptionally long distances compared to $\Lambda_{\rm QCD}$. The long distance power corrections appear to be a smaller systematic error in practical lattice QCD calculations compared to extrapolation errors or perturbative matching truncation. 

Future studies can examine the impact of different spectator models and other distributions. The twist-3 pseudodistributions whose quasi-distribution analogues were calculated in models~\cite{Bhattacharya:2020xlt, Bhattacharya:2020jfj, Bhattacharya:2021boh} and lattice QCD~\cite{Bhattacharya:2020cen, Bhattacharya:2021moj, Bhattacharya:2023nmv} are of interest for checking sum rules, Lorentz invariance, and equation of motion relations. In \cite{Aslan:2026mih, Son:2019ghf}, behavior of quasi-PDFs with $\gamma^0$ and $\gamma^z$ at small- and large- $x$ region was discussed. While at large- $x$ both quasi-PDFs with $\gamma^0$ and $\gamma^z$ presents the same behavior as they approach to light-cone PDFs, it was observed that at small- $x$ region, $\gamma^z$ approaches to light-cone PDFs faster. A similar study of pseudo-PDFs using lattice separations and different $\Gamma$ matrices could provide further insight into these differences of pseudodistributions. Finally, the first lattice QCD calculation of pseudo-GPDs~\cite{Dutrieux:2026grg} motivates a future calculation in the spectator model similar to quasi-GPD studies of Ref.~\cite{Bhattacharya:2018zxi, Bhattacharya:2019cme, Ma:2019agv}.

\section{Acknowledgments}

This project was supported by the U.S.~Department of Energy, Office of Science, Contract No.~DE-AC05-06OR23177, under which SURA-Tech operates Jefferson Lab and by the Quark-Gluon Tomography (QGT) Topical Collaboration, U.S.~DOE Award \mbox{\#DE-SC0023646}. \\

\appendix
\section{Quasi-PDF comparison}\label{app:qpdf}

This work uses the same model as the quasi-PDF calculations in Ref.~\cite{Gamberg:2014zwa}. There are some slightly different computational techniques between the approaches that create a difference in the quasi-PDF, which would not arise for the PDF or the pseudo-PDF. In the following section, the unintegrated TMD is integrated over the full amplitude while in Ref.~\cite{Gamberg:2014zwa} an on-shell cut was place between the parton fields. 

Cuts appears in the PDFs found in factorization of DIS because of the DIS amplitude's square defining the hadronic tensor with a cut which is what is actually factorized. On the other hand in a lattice QCD matrix element, there is not a squared amplitude to give a reason to introduce an on-shell cut from a sum over out states. In the above $k^-$ integral definition of the unintegrated TMD, these different definitions would both give the same result and therefore the pseudo-PDF as defined does not differ. On the other hand, the $k^z$ integral defining the quasi-PDF in Ref.~\cite{Gamberg:2014zwa}, as well as the differing $\Gamma$ structure, will lead to different integrals. 

The difference between the cut and full-amplitude treatments of the quasi-PDF integration have been studied previously by Ref.~\cite{Bhattacharya:2018zxi}, who compared the two for the scalar-diquark quasi-PDF and quasi-GPDs. They find that the cut only recovers the PDF for $x\ge 0$ but not for $x<0$. Ref.~\cite{Bhattacharya:2019cme} finds that, for $f_1$ with $P^z\gtrsim 2$ GeV and $0\le x\le 1$, the two differ little except at small $x$. We confirm this scalar-diquark behavior in Sec.~\ref{app:qpdf}, and then use it primarily as a baseline for comparing with the pseudo-PDF. Ref.~\cite{Bhattacharya:2019cme} also studies the axial-vector channel, though with a  polarization tensor choice that differs from that of Ref.~\cite{Bhattacharya:2019cme}. With the polarization sum of Refs.~\cite{Bacchetta:2008af,Gamberg:2014zwa}, the full amplitude has extra poles and the pole prescription must be chosen, as discussed below.

\subsection{Unpolarized Scalar Diquark Quasi-PDF}

For the quasi-distributions, we work with the off-lightcone kinematics $ P^\mu = (P^0, \mathbf{0}_\perp, P^z), \ P^0 = \sqrt{M^2+P_z^2}, \ k^\mu = (k^0, \mathbf{k}_\perp, k^z)$, and fix the longitudinal momentum fraction through $k^z = y P^z$. In place of the light-cone integration over $k^+$ and $k^-$, the unintegrated quasi TMD integrates over $k^0$ and $k^z$. Keeping the pole prescriptions explicit, the model Feynman rules for Fig.~\ref{fig:feynman} give a scalar quasi-TMD of the form
\begin{align}
    \tilde F_s^{[\Gamma]} (y, k_\perp^2 &; P^z) = \frac{1}{2} \int \frac{dk^0\,dk^z}{(2\pi)^2} \delta (k^z - y P^z) \frac{i (ig_s I_s)^2}{p^2 - M_s^2 + i \epsilon}
    \notag
    \\ 
    &\times \bar u (P, S) \frac{i (\slashed{k}+m)}{k^2 - m^2 + i \epsilon} \Gamma \frac{i (\slashed{k}+m)}{k^2 - m^2 + i \epsilon} u (P, S),
\end{align}
where $p \equiv P - k$ is the diquark momentum. Inserting the dipole form factor,
\begin{align}
    \tilde F_s^{[\Gamma]} (y, k_\perp^2 ; P^z) = \frac{i g_s^2}{2} \int &\frac{dk^0 dk^z}{(2\pi)^2} \frac{\delta (k^z - y P^z)}{(p^2 - M_s^2 + i \epsilon) }
    \notag 
    \\ 
    & \times \frac{\bar u (\slashed{k}+m) \Gamma (\slashed{k}+m) u}{(k^2 - \Lambda_s^2 + i \epsilon)^4}
\end{align}
where the dipole denominator picks up the Feynman prescription of the original active quark poles.

A specified pole prescription matters here, since integrating the full amplitude (as opposed to the cut diagrams of Ref.~\cite{Gamberg:2014zwa}) requires knowledge of the complete pole structure of the integral. This point is further emphasized in the axial vector diquark quasi-PDF discussion in App.~\ref{app:vector_diq_quasi}. We compute the unpolarized scalar diquark quasi-PDF with the choice $\Gamma = \gamma^z$. We omit the explicit result here, though it can be found in Ref.~\cite{scalar_quasi_notebook}.

The difference in the cut and full amplitude quasi-distributions is more than a modeling choice. Because the PDF vanishes outside of the lightcone momentum fraction support $x \in [0,1]$, it generally may exhibit a jump discontinuity from $0$ to some finite value at the endpoints $x=0,1$. Though both the cut and amplitude quasi-PDFs converge to the PDF in the physical momentum region, they differ at finite $P^z$, and only the amplitude quasi-PDF correctly reproduces the discontinuous behavior at the boundaries.

\subsection{Unpolarized Axial Vector Diquark Quasi-PDF}
\label{app:vector_diq_quasi}
For the axial-vector diquark,
\begin{align}
    \tilde F_a^{[\Gamma]} ( & y, k_\perp^2 ; P^z) = \frac{1}{2} \int \frac{dk^0\,dk^z}{(2\pi)^2} \delta (k^z - y P^z) \frac{i d_{\mu\nu} \big(i \frac{g_a}{\sqrt2} I_a \big)^2}{p^2 - M_a^2 + i \epsilon}
    \notag
    \\ 
    &\times \bar u  \gamma^\mu \gamma_5 \frac{i (\slashed{k}+m)}{k^2 - m^2 + i \epsilon} \Gamma \frac{i (\slashed{k}+m)}{k^2 - m^2 + i \epsilon} \gamma^\nu \gamma_5  u,
\end{align}Because the separation is now along $n_z^\mu=(0,\mathbf{0}_\perp,1)$, with $n_z^2=-1$ and $n_z\cdot v=-v_z$, the light-cone polarization sum of Eq.~\eqref{eq:LC_polarization} is replaced by
\begin{align}
    d^{\mu\nu} = -g^{\mu\nu}
    & + \frac{n_z\cdot p (n_z^\mu p^\nu + n_z^\nu p^\mu) - (p^2 n_z^\mu n_z^\nu + n_z^2 p^\mu p^\nu)}{(n_z\cdot p)^2-n_z^2p^2} ,
\end{align}
as in Ref.~\cite{Gamberg:2014zwa}. However, for this choice of polarization, we encounter additional poles in $k^0$ that lack a fixed prescription. 

Inserting the dipole form factor and polarization sum, choosing $\Gamma = \gamma^z$, and carrying out the numerator algebra leads to
\begin{align}
    \tilde f_1^a &(y, k_\perp^2; P_z) = i g_a^2 P^z \int \frac{dk^0}{(2\pi)^2} \bigg[ 
    \notag
    \\ & \hspace{4em} \frac{k_\perp^2 + (m + y M)^2 - (k^0 - yP^0)^2}{[p^2 - M_a^2 + i \epsilon] (k^2 - \Lambda_a^2 + i \epsilon)^4} \notag
    \\ &  +\frac{2 y P_0^2 k_\perp^2}{[ p^2 - M_a^2 + i \epsilon] (k^2 - \Lambda_a^2 + i \epsilon)^4 (p_0^2 - k_\perp^2)} \bigg].
\end{align}
The first term has no ambiguity of prescription, and can be evaluated straightforwardly by combining the denominators using a Feynman parameter and evaluating the contour integral. However, the second term here contains additional poles at $k^0 = P^0 \pm k_\perp$ from the polarization tensor that carry no preferred propagator prescription. This ambiguity in the pole structure of the second term requires choosing a prescription to evaluate the integral.

It should be noted that this is a feature of the particular choice for the polarization sum. These additional poles can be avoided by picking a different form for the polarization sum. For example, Ref. \cite{Bhattacharya:2019cme} use a polarization tensor with no dependence on the diquark momentum, which introduces no additional poles in $k^0$. However, because our purpose here is to compare with \cite{Gamberg:2014zwa}, we keep the ambiguity. 

There are four choices for regulating the pole by giving it a small imaginary part: 
\begin{enumerate}
    \item Feynman: $p_0^2 - k_\perp^2 + i \epsilon; \ k^0 = P^0 \pm (k_\perp - i \epsilon)$   
    \item Anti-Feynman: $p_0^2 - k_\perp^2 - i \epsilon; \ k^0 = P^0 \pm (k_\perp + i \epsilon)$
    \item Both UHP (advanced in $k^0$, retarded in $p^0$): $(p_0 + i \epsilon)^2 - k_\perp^2; \ k^0 = P^0 \pm k_\perp + i \epsilon$
    \item Both LHP (retarded in $k^0$, advanced in $p^0$): $(p_0 - i \epsilon)^2 - k_\perp^2; \ k^0 = P^0 \pm k_\perp - i \epsilon$.
\end{enumerate}
Some of these choices introduce pinch singularities into the integral, while others remain finite. Picking a prescription, just as any other regulation choice (such as adding a mass or cutoff) thus becomes a modeling choice, so we do not continue with a comparison of the axial vector quasi-PDFs with this ambiguity. Nonetheless, this discussion still emphasizes the difference in the cut and full amplitude treatments of the quasi-PDFs, with the two approaches resulting in distinct distributions.

\begin{figure}[b]
    \centering
    \includegraphics[width=0.8\linewidth]{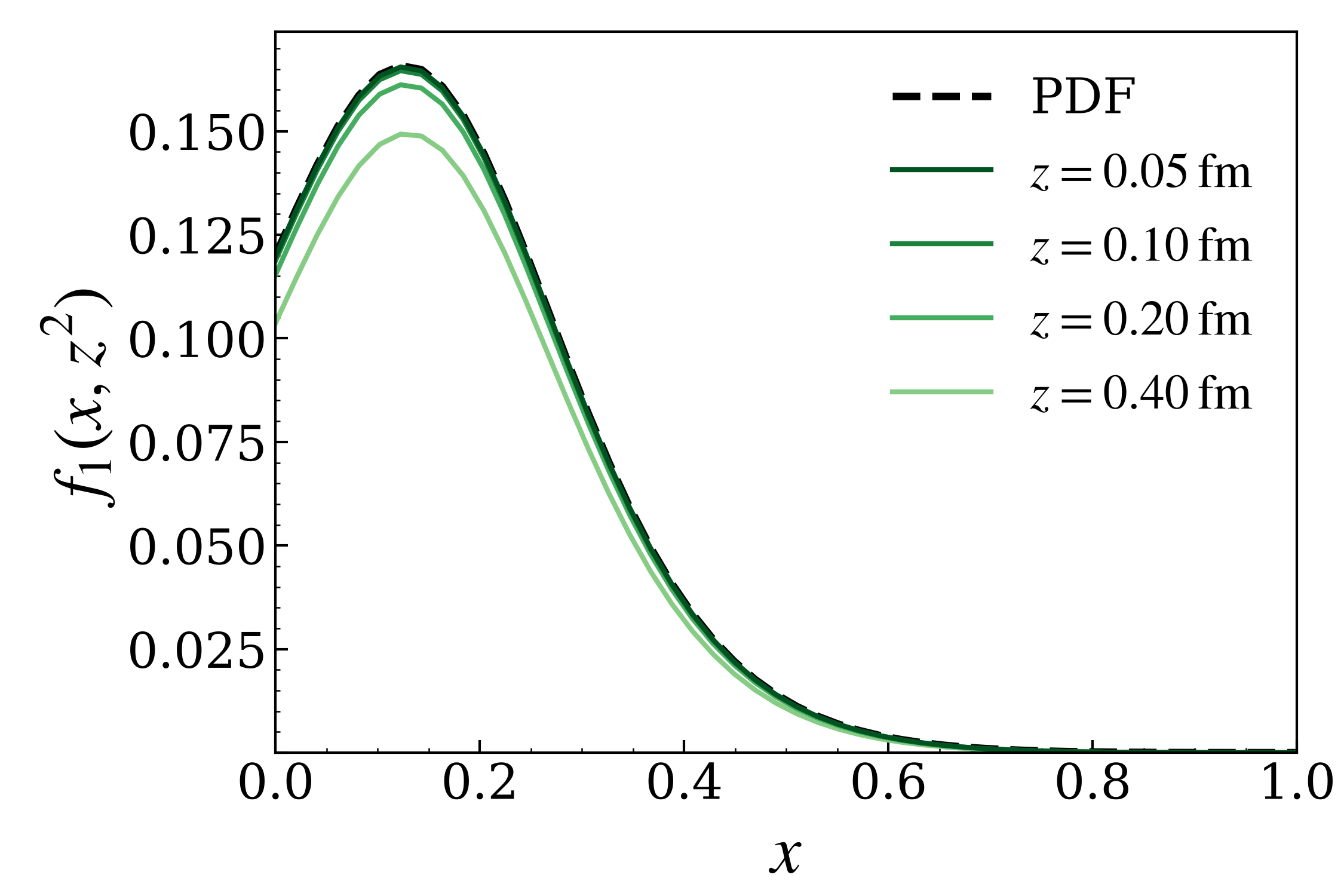}
    \includegraphics[width=0.8\linewidth]{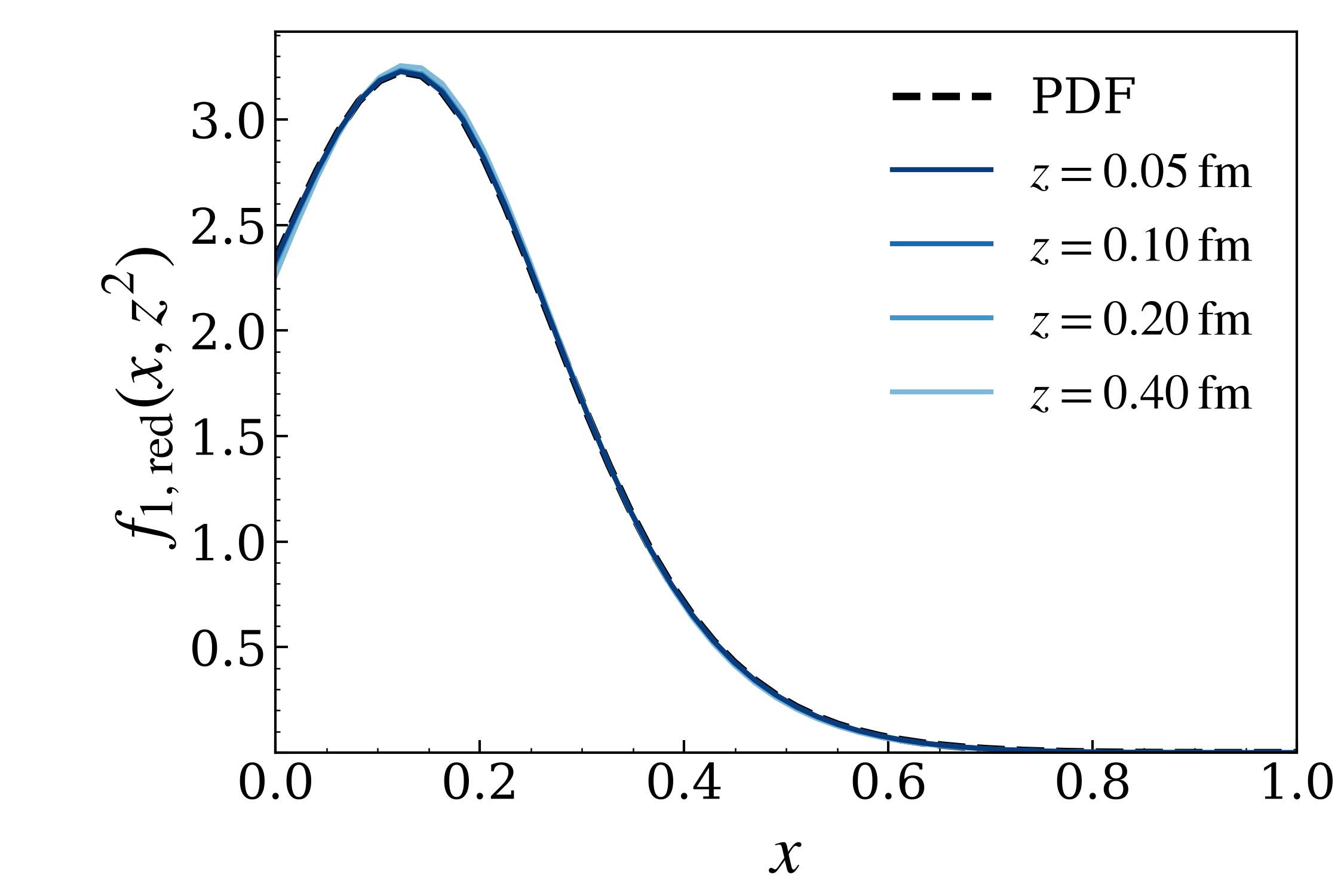}
    \caption{The quark PDF in the scalar diquark model compared to the pseudo-PDF (Upper) and reduced pseudo-PDF (Lower).}
    \label{fig:scalar-pseudo}
\end{figure}

\begin{figure}[t]
    \centering
    \includegraphics[width=0.8\linewidth]{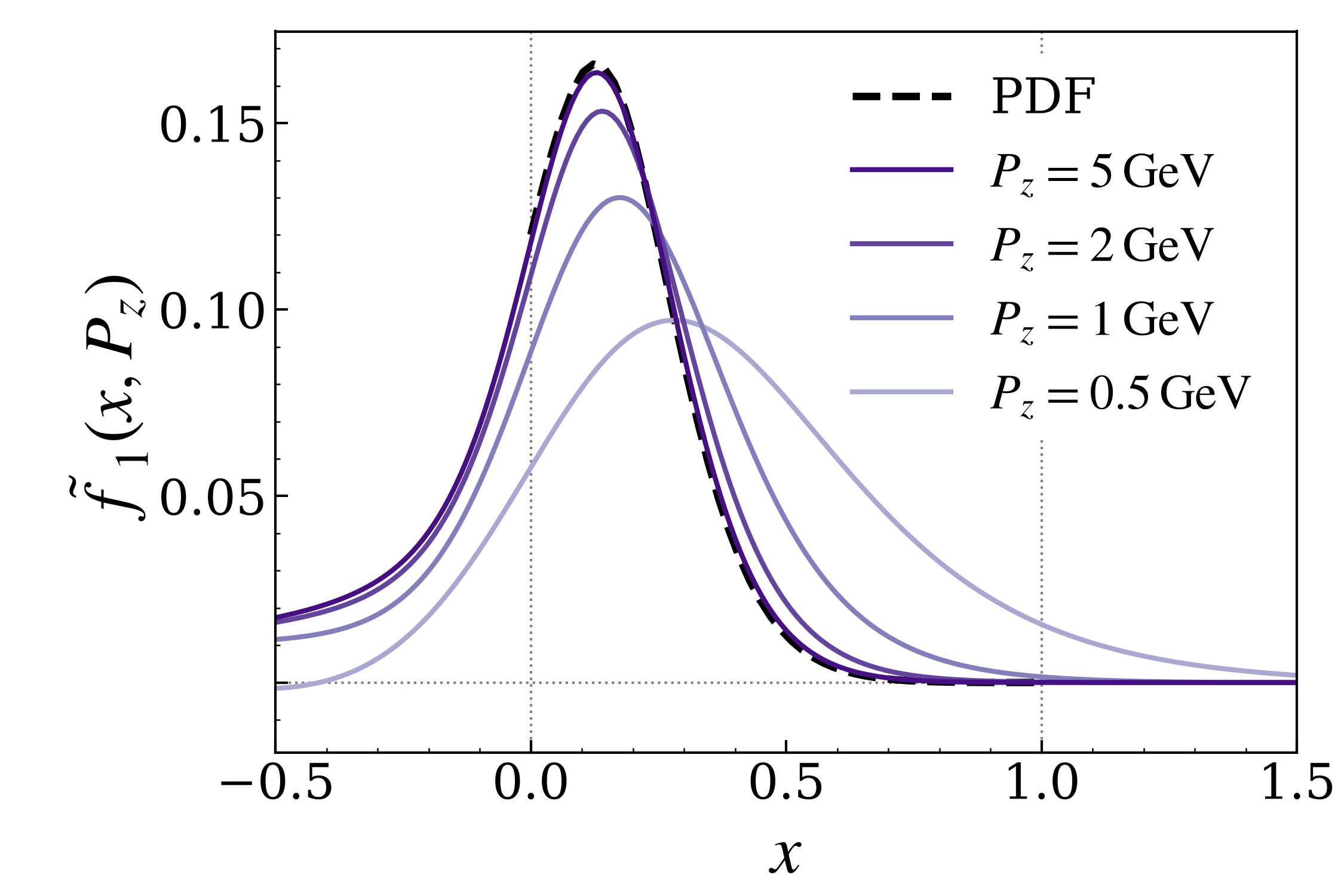}
    \includegraphics[width=0.8\linewidth]{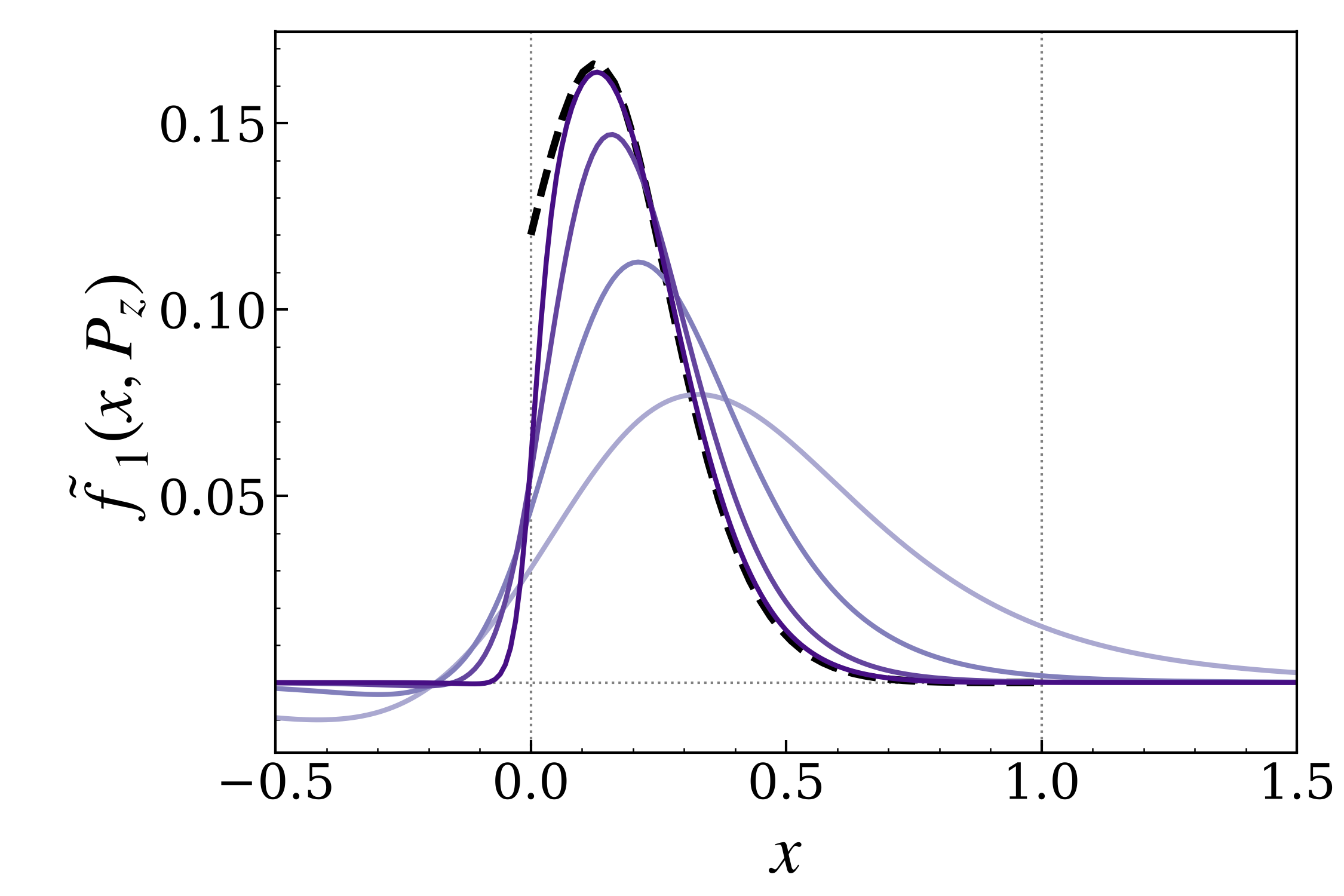}
    \caption{The quark PDF in the scalar diquark model compared to the quasi-PDF calculated with (upper) an on-shell cut and (lower) the complete amplitude.}
    \label{fig:scalar-quasi}
\end{figure}

\subsection{Convergence of the Scalar Contribution}
The scalar diquark model itself is a valid system to consider the numerical convergence of parton distributions, even if its parameters are not tuned to reproduce QCD as the proper flavor decomposition was. The mass and coupling parameters for the up quark contribution will be used, without the normalization factor (i.e. $g_s =1$). 

Fig.~\ref{fig:scalar-pseudo}
shows the pseudo-PDFs at different values of their scales. As before, the reduced pseudo-PDF shows dramatic reduction in power corrections, with the pseudo-PDF and PDF nearly indistinguishable even at $z = 0.4$ fm. Fig.~\ref{fig:scalar-quasi} shows the quasi-PDF calculated with the on-shell cut or with the complete amplitude. At finite $P^z$, the two distributions are distinct across their support, particularly in the low $x$ region. Both converge to the PDF for $x \in [0,1]$ as $P^z \to \infty$. However, their behavior outside this region is distinct, even in the lightcone limit, with the cut approximation remaining finite while the fully integrated distribution correctly vanishes as $P^z \to 0$. 

\begin{figure}[!b]
    \includegraphics[width=0.8\linewidth]{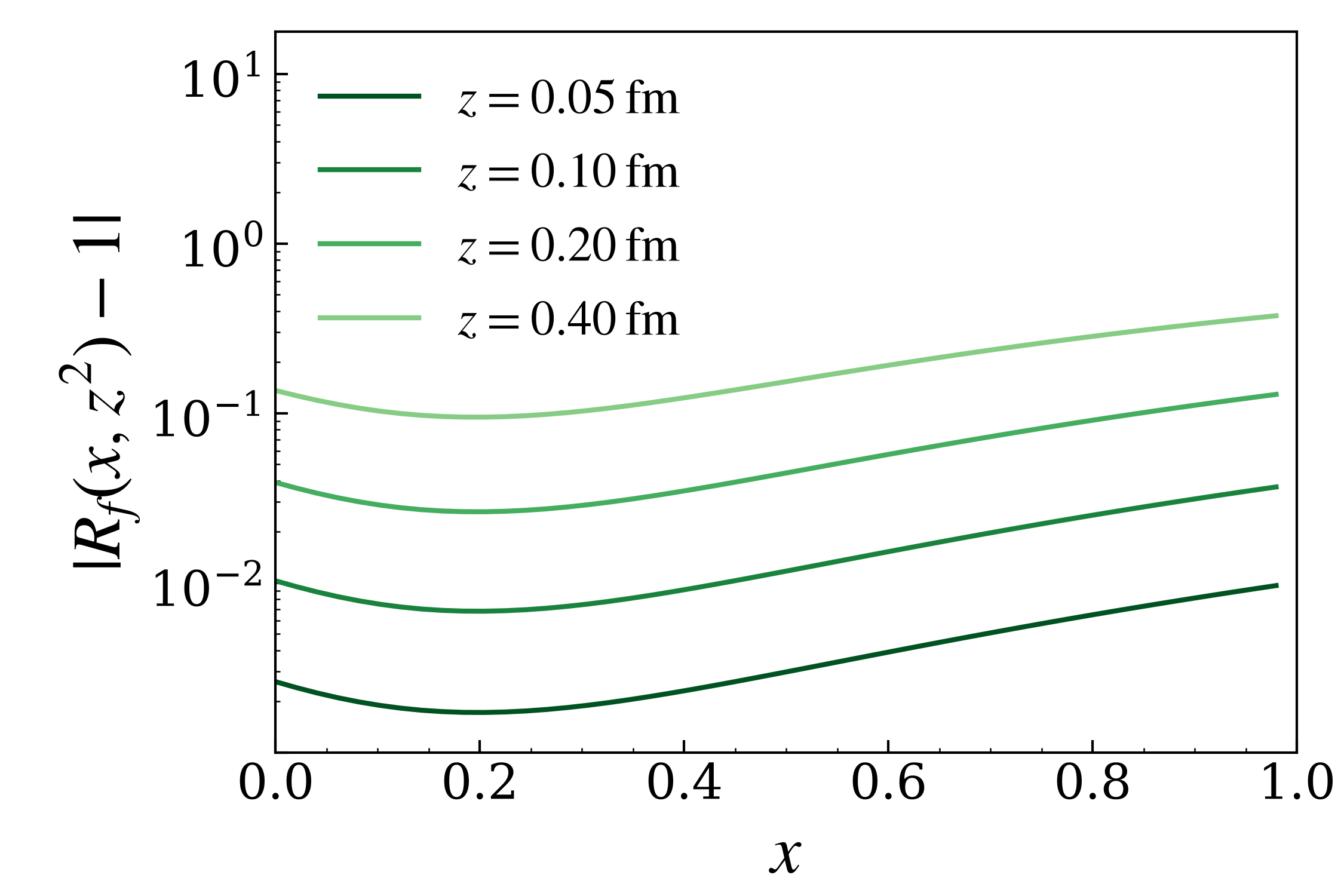}
    \includegraphics[width=0.8\linewidth]{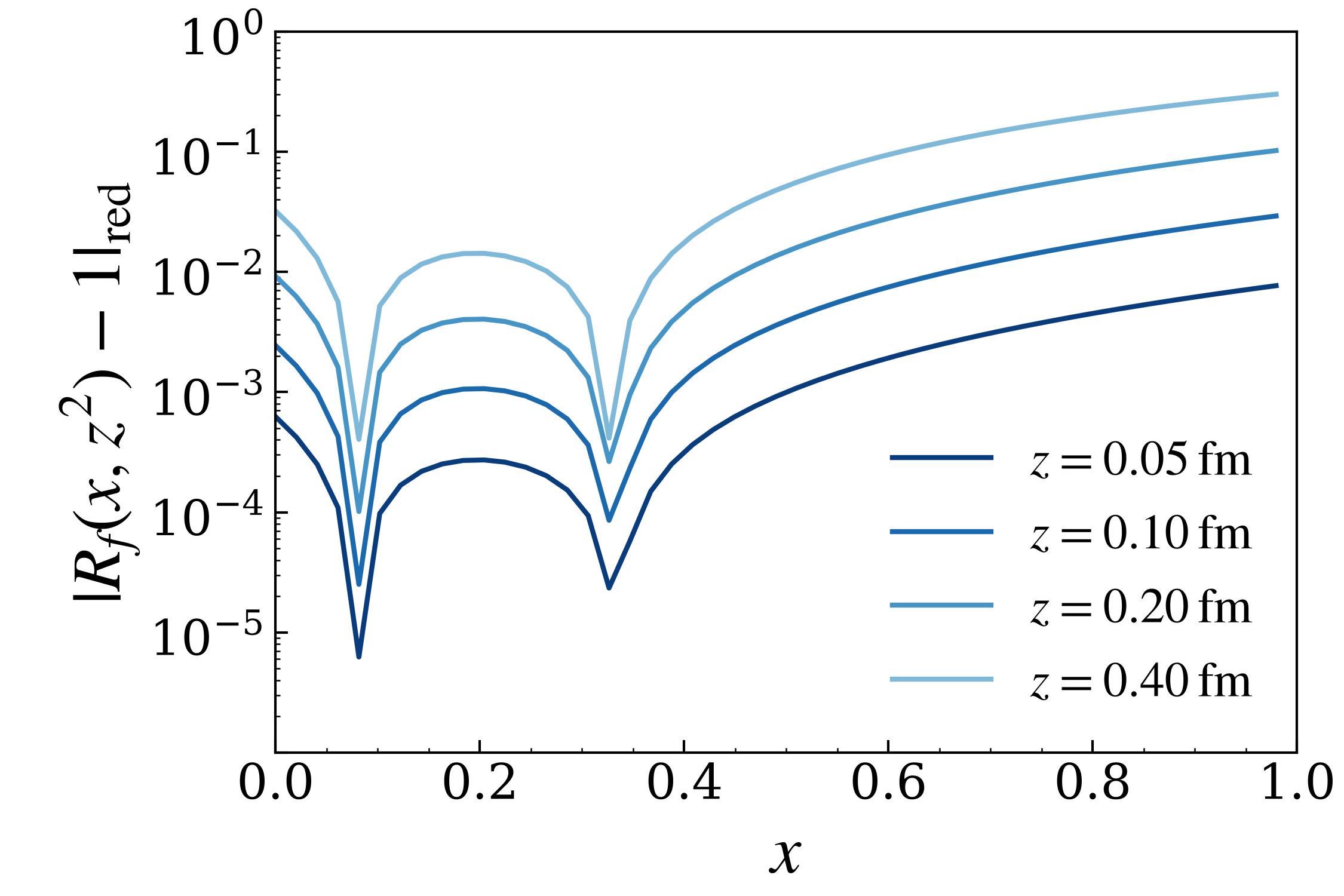}
    \includegraphics[width=0.8\linewidth]{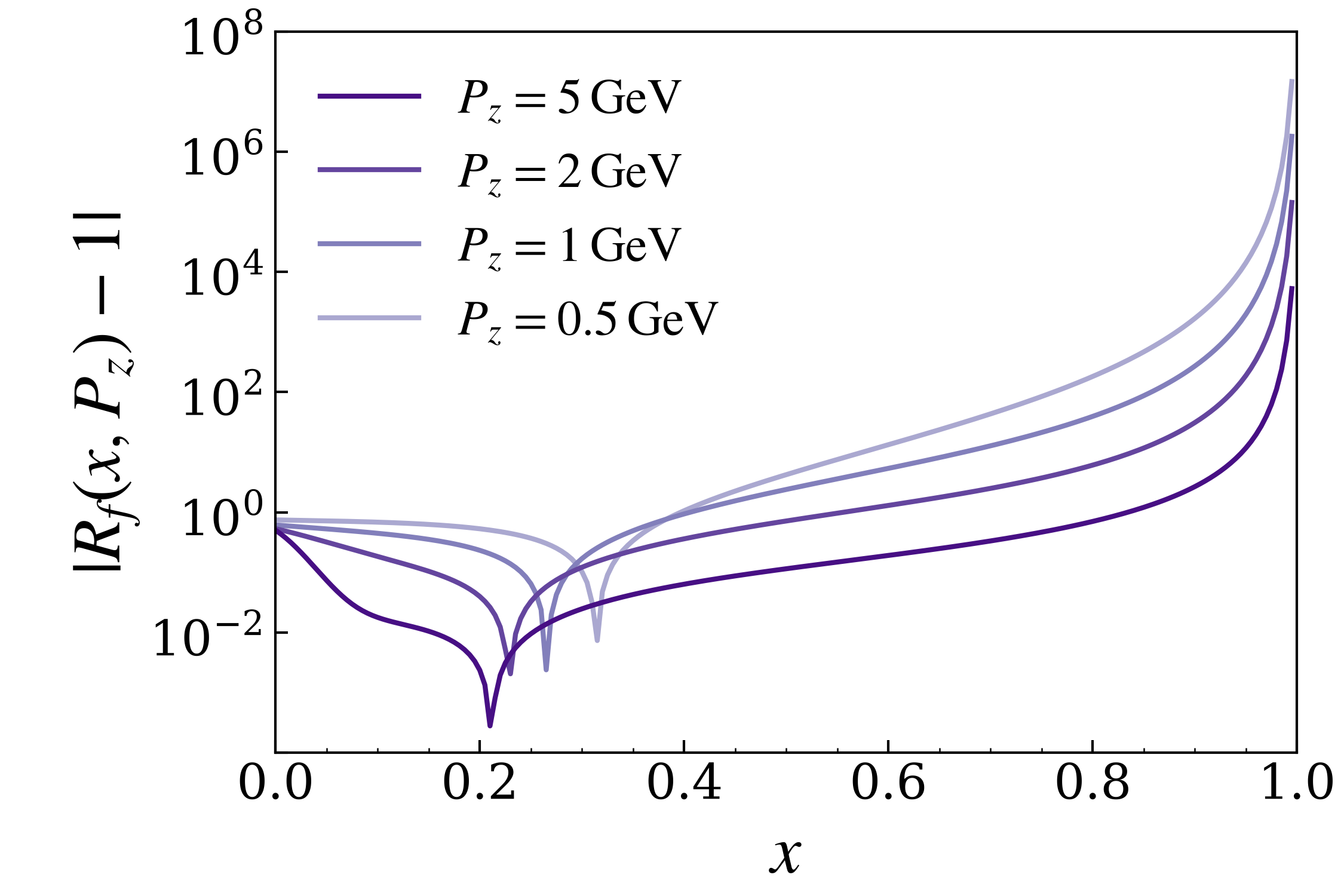}
    \caption{The relative deviation of the pseudo-PDF (upper), reduced pseudo-PDF (middle), and quasi-PDF (lower) from the light cone PDF in the scalar diquark model.}
    \label{fig:scalar-quasi-ratio}
\end{figure}

Fig.~\ref{fig:scalar-quasi-ratio} shows the relative deviation of the pseudo-PDF, reduce pseudo-PDF, and full amplitude quasi-PDF, where $R(x,P_z) = \tilde{f}(x,P_z)/f(x)$, from the lightcone PDF. For pseudodistributions, the general pattern of convergence remains, particularly when the reduced distribution is used. For the quasi-PDF, this bias in $x>0.5$ systematically rises more rapidly with $x$ than the unpolarized pseudo-PDF does, showing significant overestimate in that region. 

For comparison of scales between the two, a separation of $z=0.2$ fm is approximately the same scale as a momenta of $P^z=1$ GeV, so at the same $z^{-1}=P^z$, the quasi-PDF has significantly larger relative deviation from the light-cone distribution. Only at $P^z=10$ GeV, which is unrealistic for controlled lattice calculation, do the power corrections manage to shrink to below 1\%, excluding the narrow window where all quasi-PDFs switch from overestimation to underestimation. The power corrections of the flavor dependent quasi-distributions in Ref.~\cite{Gamberg:2014zwa}, which use the on-shell cuts, also are significantly larger than the comparable reduced pseudo-PDF at $P^z=z^{-1}$. 

The relative size of power corrections for pseudo-PDFs and quasi-PDFs were also observed in Ref.~\cite{Braun:2018brg,Braun:2024snf} which studied models based upon renormalons, where the quasi-PDF's power corrections were generally an order of magnitude larger than the pseudo-PDF. In fact, the pseudo-PDF was proposed as a way of minimizing power corrections and off-light-cone behavior. Simple TMD models showed that quasi-distributions need $P^z\sim 10 \Lambda_{\rm QCD}$ to be near the light-cone behavior~\cite{Radyushkin:2017cyf}. Ref.~\cite{Gao:2026jkl} demonstrates the importance of using scales above $2$ GeV in practical lattice QCD calculations to obtain agreement with phenomenology up to the $\mathcal{O}(10\%)$ statistical error of the final PDF.

\bibliography{bib}
\end{document}